\documentclass[conference]{IEEEtran}
\IEEEoverridecommandlockouts

\usepackage[dvipsnames,table]{xcolor}
\usepackage{tikz}
\usetikzlibrary{arrows.meta}
\usepackage{cite}
\usepackage{amsmath,amssymb}
\usepackage{graphicx}
\usepackage{booktabs}
\usepackage{tabularx}
\usepackage{multirow}
\usepackage{xspace}
\usepackage{siunitx}
\usepackage{algorithm}
\usepackage{algpseudocode}
\usepackage{pdftexcmds}
\usepackage{xurl} %
\usepackage[hidelinks]{hyperref}
\usepackage{soul}

\newif\ifshowtodos        \showtodostrue        %
\newif\ifshowcomments     \showcommentstrue     %
\newif\ifshowplaceholders \showplaceholderstrue %
\newif\ifshowmarks        \showmarkstrue        %
\newif\ifinlinetodos      \inlinetodosfalse     %

\newif\ifanonymous \anonymousfalse

\newif\ifsubmissionmode \submissionmodetrue
\ifsubmissionmode
  \showtodosfalse \showcommentsfalse \showplaceholdersfalse \showmarksfalse
\fi

\newcommand{\ours}{\textsc{Kakuro}\xspace}
\newcommand{\mikado}{Mikado\xspace}
\newcommand{\grg}{GRG\xspace}
\newcommand{\spmv}{SpMV\xspace}
\newcommand{\spmm}{SpMM\xspace}
\newcommand{\sptrsv}{SpTRSV\xspace}
\newcommand{\wse}{WSE\xspace}

\newcommand{\wsethree}{WSE-3\xspace}
\newcommand{\pe}{PE\xspace}
\newcommand{\pes}{PEs\xspace}
\newcommand{\csl}{CSL\xspace}

\newcommand{\gwas}{GWAS\xspace}
\newcommand{\speedup}[1]{$#1\times$}

\newcommand{\pca}{PCA\xspace}

\newcolumntype{R}{>{\raggedleft\arraybackslash}X}
\newcolumntype{L}{>{\raggedright\arraybackslash}X}

\makeatletter
\let\IEEEorigmakecaption\@makecaption
\long\def\@makecaption#1#2{%
  \ifx\@captype\@IEEEtablestring
    \setbox\@tempboxa\hbox{\normalfont\footnotesize #1:\nobreakspace\nobreakspace #2}%
    \ifdim\wd\@tempboxa>\hsize
      \setbox\@tempboxa\hbox{\normalfont\footnotesize #1:\nobreakspace\nobreakspace}%
      \parbox[t]{\hsize}{\normalfont\footnotesize\noindent\unhbox\@tempboxa#2}%
    \else
      \hbox to\hsize{\normalfont\footnotesize\hfil\box\@tempboxa\hfil}%
    \fi
    \par\addvspace{0.5\baselineskip}\@IEEEtablecaptionsepspace
  \else
    \IEEEorigmakecaption{#1}{#2}%
  \fi}
\makeatother

\newcommand{\secref}[1]{Section~\ref{#1}}

\definecolor{tbccolor}{RGB}{0,120,130}

\definecolor{novcolor}{RGB}{20,110,40}

\definecolor{jzcolor}{RGB}{118,66,178}

\definecolor{todoyellow}{RGB}{255,240,150}
\definecolor{todored}{RGB}{255,200,200}
\definecolor{todoblue}{RGB}{200,220,255}
\definecolor{todogray}{RGB}{225,225,225}
\definecolor{todopurple}{RGB}{230,205,255}

\newcounter{todocounter}
\newwrite\todofileD  \immediate\openout\todofileD=\jobname.1d.tdo
\newwrite\todofileW  \immediate\openout\todofileW=\jobname.1w.tdo
\newwrite\todofileM  \immediate\openout\todofileM=\jobname.3w.tdo
\newwrite\todofileX  \newif\iftodofileXopen   %
\newcommand{\todoclosefiles}{\immediate\closeout\todofileD
  \immediate\closeout\todofileW \immediate\closeout\todofileM
  \iftodofileXopen\immediate\closeout\todofileX\fi}
\AtEndDocument{\clearpage\todoclosefiles}
\makeatletter
\def\todo@firsttag#1,#2\@nil{#1}
\newcommand{\todowriteentry}[3]{%
  \begingroup
    \edef\todo@bucket{\expandafter\todo@firsttag#2,\@nil}%
    \ifnum\pdf@strcmp{\todo@bucket}{1d}=0 \let\todo@file\todofileD\else
    \ifnum\pdf@strcmp{\todo@bucket}{1w}=0 \let\todo@file\todofileW\else
    \ifnum\pdf@strcmp{\todo@bucket}{3w}=0 \let\todo@file\todofileM\else
    \iftodofileXopen\else\immediate\openout\todofileX=\jobname.xx.tdo\global\todofileXopentrue\fi
    \let\todo@file\todofileX\fi\fi\fi
    \edef\x{\write\todo@file{\noexpand\todoentry{\thetodocounter}{#1}{#2}{\detokenize{#3}}{\noexpand\thepage}}}\x
  \endgroup}
\makeatother

\makeatletter
\newcommand{\todoflushheading}{\if@noskipsec\leavevmode\par\fi}
\makeatother

\definecolor{todoinktext}{RGB}{170,80,0}

\protected\long\def\todoentry#1#2#3#4#5{\item[\textbf{#1}] \textsf{[#2, #3]} #4 \hfill\textit{p.\,#5}}
\newcommand{\todobucketlist}[2]{%
  \IfFileExists{\jobname.#2.tdo}{%
    \subsection*{#1}
    \begin{list}{}{\setlength{\leftmargin}{2.5em}\setlength{\labelwidth}{2em}%
        \setlength{\itemsep}{1pt}\setlength{\parsep}{0pt}}
      \item[--] \emph{generated from the previous LaTeX run; rebuild to refresh}
      \input{\jobname.#2.tdo}
    \end{list}}{}}

\ifanonymous
  \hypersetup{pdfauthor={Anonymous}, pdftitle={ISC 2027 submission}}
\fi

\begin{document}

\title{Sparse Triangular Solves on the Genotype Representation Graph at Wafer Scale}

\ifanonymous
  \author{\IEEEauthorblockN{Anonymous Author(s)}
  \IEEEauthorblockA{Paper submission to the ISC 2027 Research Paper track}}
\else
  \author{%
  \IEEEauthorblockN{Arman Margarian\IEEEauthorrefmark{1}\IEEEauthorrefmark{4},
    Jefferson Zhou\IEEEauthorrefmark{1}\IEEEauthorrefmark{4},
    Zenchang Sun\IEEEauthorrefmark{1}\IEEEauthorrefmark{4},
    Yifan Li\IEEEauthorrefmark{1},
    Qingyao Sun\IEEEauthorrefmark{1},\\
    Luk Burchard\IEEEauthorrefmark{2},
    Max Xiaohang Zhao\IEEEauthorrefmark{2},
    Giulia Guidi\IEEEauthorrefmark{1}\IEEEauthorrefmark{3}}
  \IEEEauthorblockA{\IEEEauthorrefmark{1}Cornell University, Ithaca, NY, USA}
  \IEEEauthorblockA{\IEEEauthorrefmark{2}Cerebras Systems Inc., Sunnyvale, CA, USA} %
  \IEEEauthorblockA{\IEEEauthorrefmark{3}Lawrence Berkeley National Laboratory, Berkeley, CA, USA}
  \IEEEauthorblockA{\IEEEauthorrefmark{4}These authors contributed equally.}}
\fi

\maketitle
\begin{abstract}
Biobank analyses, such as \pca, repeatedly multiply a genotype matrix by a vector. 
The genotype representation graph compresses this matrix losslessly, and recent work expresses these products as sparse triangular solves and level-set sparse matrix-vector multiplies.
Even with compression, these traversals dominate the runtime of \pca on GPUs.

In this work, we introduce \ours, a wafer-scale design for genotype representation graph traversal that stores the compressed graph in the distributed SRAM of a Cerebras WSE-3 and solves it with a static, barrier-free schedule of row reductions and column broadcasts, executing the transposed solve by reversing the dataflow.
The host-side graph reduction and latency-aware placement accelerate the solve by up to 3.3$\times$.
Because host transfers dominate individual solves on the CS-3, we co-design the graph traversals and the Lanczos eigensolver for \pca. 
Both traversals are fused over a single copy of the graph, and the Lanczos basis and vector updates remain on the wafer.
On three simulated genotype graphs with up to one million haplotypes and Chromosome 1 of the public 1000 Genomes panel, \ours computes 30 principal components 11.5 to 18.3$\times$ faster than FP32 Lanczos on a single NVIDIA GH200, with both systems using resident graphs, identical starting vectors, and the same number of Lanczos iterations.
The I/O model quantifies when successive on-wafer operator applications amortize host communication, and the cycle model predicts the solve cycles of 44 held-out graphs, including 1000 Genomes, with a maximum error of 1.5\%.
\end{abstract}


\section{Introduction}
\label{sec:introduction}
Biobanks now hold the genomes of hundreds of thousands of people, including the roughly 500,000 individuals genotyped by the UK Biobank~\cite{bycroft2018ukb} and the more than 500,000 whole genomes released by All of Us~\cite{allofus2024}.
This cohort is represented by a sparse binary matrix $G$ with one row per haplotype (one copy of a chromosome) and one column per variant, which is a site where haplotypes differ, so only the variation is stored instead of entire sequences.
For a single chromosome, it has hundreds of thousands of rows, millions of columns, and tens of billions of nonzeros.
The mixed-model association tests~\cite{loh2015boltlmm,mbatchou2021regenie} and principal component analysis (\pca)~\cite{price2006eigenstrat} are iterative methods that spend much of their time multiplying $G$ or $G^\top$ by one or a few vectors~\cite{li2026mikado}, hundreds of times per solve, and then do so repeatedly for every trait, held-out chromosome, and data revision.
For example, a single \pca can take hours on a CPU node even with out-of-core approaches~\cite{li2023pcaone}.

The genotype representation graph (\grg) compresses $G$ losslessly~\cite{dehaas2025grg}.
Its leaves are haplotypes; each variant is attached to a single node, and a haplotype carries that variant exactly when its leaf is reachable from that node.
Because haplotypes that share an ancestor also share long stretches of inherited DNA, a set of carriers common to many variants is represented by a single internal node they share.
The product $G^\top w$ then propagates the haplotype weights up the graph once, with each node adding the sums of its children and each variant reading the sum at its node.
The cost is therefore proportional to the number of edges rather than to the number of nonzeros.
The graph is unchanged across products, so an accelerator pays the graph transfer cost once per chromosome.
In a simulated 400,000-haplotype cohort~\cite{li2026mikado}, the Chromosome~1 matrix has 65.1 billion nonzeros and 310 million edges; on the public 1000 Genomes panel, the ratio is about 17.
The \grg library computes the traversal using a single CPU thread per chromosome~\cite{dehaas2025grg}.
The \mikado approach~\cite{li2026mikado} reformulates traversal as sparse linear algebra: ordered by level, the adjacency matrix is strictly block lower triangular, so $Gv$ and $G^\top w$ become sparse triangular solves (\sptrsv) composed of block sparse matrix-vector multiplies (\spmv) that vendor libraries run on CPUs and GPUs (\secref{sec:bg-triangular}).
On the GPU, this formulation is more than $400\times$ faster than the single-threaded \grg library for the matrix-vector product kernel~\cite{li2026mikado}.
This paper adopts that formulation and redesigns its execution for a spatial mesh.

On a single NVIDIA GH200, the combined upward and downward traversals account for 83.6--94.6\% of the profiled \pca{} execution time. To improve end-to-end performance, it is therefore necessary to further accelerate these traversals.
A spatial architecture is a natural candidate because the genotype representation graph is shallow and wide, so each level provides work for many processors at once.
Provided the graph fits in memory, each processor reads its share from its local memory, and aggregate memory bandwidth scales with the number of processors.
The Cerebras Wafer-Scale Engine (\wse), in its third generation \wsethree, stores the graph this way in on-chip memory.
It has about 900,000 cores, called processing elements (\pes), arranged in a 2D mesh, and \SI{44}{\giga\byte} of SRAM~\cite{cerebrasMemory,cerebrasSDK} evenly distributed throughout the \pes as local memory.
On Chromosome~1 of the 400,000-haplotype cohort, the solve uses about \SI{23}{\giga\byte} of SRAM (40,992 bytes on each of 570,025 \pes), while the materialized matrix requires about \SI{130}{\giga\byte} even in packed format, which is three times the SRAM of the whole wafer (Table~\ref{tab:datasets}).
Thus, every graph edge can reside on the \pe that uses it.
The wafer has neither vendor sparse libraries nor the stream and event features of modern GPUs, and each \pe has only \SI{48}{\kibi\byte} of memory.
The solve therefore has to be redesigned, and because the fixed cost of a host round trip is greater than the cost of the entire solve, a fast kernel on its own is not sufficient.

This paper introduces \ours\footnote{The Japanese cross-sums puzzle, whose row and column sums echo \ours’s row reductions and column broadcasts.}, which performs \grg traversal on the \wsethree as a statically scheduled \sptrsv and keeps every vector of an iterative method on the wafer.
The paper makes three main contributions:

\begin{itemize}
  \item A barrier-free static block scheduling method for \sptrsv on a spatial mesh stores the graph once and executes the transposed solve as reverse dataflow on the same tables.
  It accepts any fixed sparse, lower-triangular matrix that fits in memory and is best suited to shallow, wide graphs reused across products, such as \grg{}s;
  \item A host-side planning approach, which uses exact graph reductions and latency-aware placement along with a closed-form trade-off between travel distance and load concentration configured by a cycle model for each \pe row, together reduces the solve time by up to \speedup{3.3}; 
  \item \pca of genotype data as a complete application, with an operator that fuses $G^\top$ and $G$ over one copy of the \grg, and a Lanczos eigensolver whose basis and reductions remain on the wafer.
\end{itemize}

\section{Background}
\label{sec:background}
\subsection{Genotype Products and Genotype Representation Graph}
\label{sec:bg-genomics}
\label{sec:bg-grg}

\begin{figure}[t]
  \centering
  \begingroup%
\definecolor{ink}{HTML}{22272A}%
\definecolor{carrier}{HTML}{0072B2}%
\begin{tikzpicture}[
  x=1pt,y=1pt,inner sep=0pt,outer sep=0pt,text=ink,
  font=\fontfamily{phv}\fontsize{8}{10}\selectfont,
  vertex/.style={draw=ink,line width=.5pt},
  internal/.style={vertex,circle,minimum size=13pt},
  leaf/.style={vertex,minimum height=12pt,minimum width=14pt},
  shared/.style={draw=carrier,line width=.85pt,fill=carrier!9},
  edge arrow/.style={-{Latex[length=4pt,width=2.8pt]},shorten >=.4pt,
                    draw=ink!80,line width=.5pt},
  shared arrow/.style={edge arrow,draw=carrier,line width=.85pt}
]
  \node[internal]        (p5) at (-55,39) {5};
  \node[internal]        (p6) at ( 55,39) {6};
  \node[internal,shared] (p4) at (0,20) {4};
  \node[leaf]         (h0) at (-78,0) {0};
  \node[leaf,shared]  (h1) at (-26,0) {1};
  \node[leaf,shared]  (h2) at ( 26,0) {2};
  \node[leaf]         (h3) at ( 78,0) {3};

  \draw[edge arrow] (p5) -- (h0);
  \draw[edge arrow] (p5) -- (p4);
  \draw[edge arrow] (p6) -- (p4);
  \draw[edge arrow] (p6) -- (h3);
  \draw[shared arrow] (p4) -- (h1);
  \draw[shared arrow] (p4) -- (h2);

  \node[anchor=east] at ([xshift=-4pt]p5.west) {$m_0$};
  \node[anchor=west] at ([xshift= 4pt]p6.east) {$m_3$};
  \node[anchor=west,text=carrier] at ([xshift=6pt,yshift=-1pt]p4.east) {$m_1,m_2$};
  \node[anchor=west] at ([xshift=4pt]h3.east) {$m_4$};
  \foreach \i in {0,...,3}
    \node[anchor=base] at ([yshift=-13pt]h\i.center) {$w_{\i}$};

  \draw[carrier,line width=.6pt] (-26,-17) -- (-26,-20) -- (26,-20) -- (26,-17);
  \node[anchor=base,text=carrier] at (0,-29) {Carriers of $m_1$ and $m_2$};

  \node[anchor=base west] at (-78,-41) {\bfseries UP};
  \node[anchor=base west] at (-78,-51) {\bfseries DOWN};
  \node[anchor=base west] at (-46,-41) {$G^\top w$};
  \node[anchor=base west] at (-46,-51) {$Gv$};
  \node[anchor=base west] at (-18,-41) {Reuse $w_1+w_2$ for $m_1,m_2$.};
  \node[anchor=base west] at (-18,-51) {Add $v_1+v_2$ to leaves $1,2$.};
\end{tikzpicture}%
\endgroup%
\caption{A \grg example: The edges point from parents to descendants; leaves 0 to 3 are haplotypes, and mutations $m_1$ and $m_2$ share node~4, carried by haplotypes 1 and 2.
\textsc{Up} ($G^\top w$) runs against the edges and computes $w_1 + w_2$ once for both mutations, while \textsc{Down} ($Gv$) runs along them and adds $v_1 + v_2$ to both carriers.}
  \label{fig:grg-example}
\end{figure}
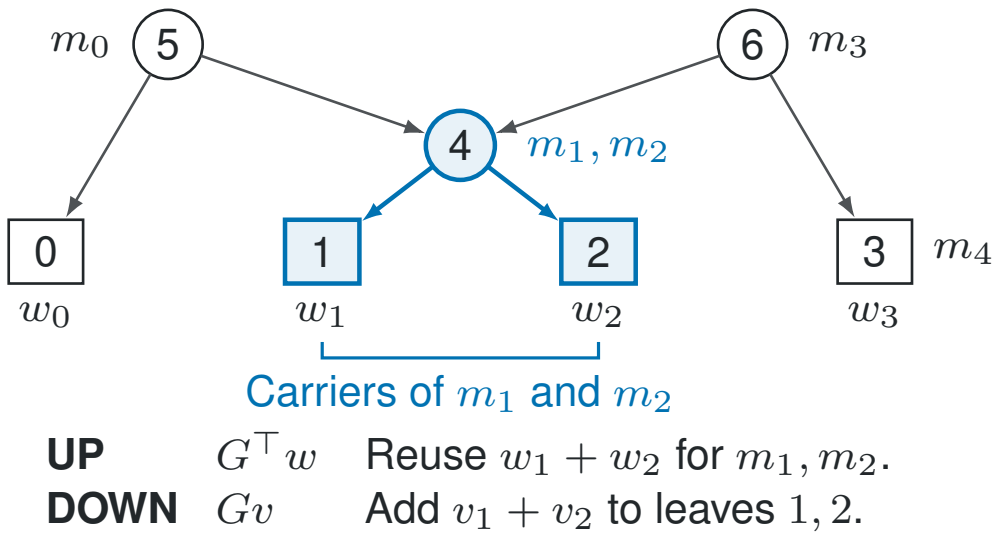

Each individual has two copies of each chromosome, called \emph{haplotypes}, and the variants present at a genomic position are called \emph{alleles}.
In population genetics, $G \in \{0,1\}^{n \times m}$ is a sparse matrix of haploid genotypes with $n$ haplotypes (called samples below) and $m$ variant alleles, where $G_{ij} = 1$ when haplotype $i$ carries allele $j$.
Then $Gv$ aggregates the variant weights for each haplotype, and $G^\top w$ aggregates the haplotype weights for each variant.
\pca computes the leading eigenvectors of the centered, standardized relatedness operator, whose 10 to 40 components capture ancestry and serve as covariates in downstream models~\cite{price2006eigenstrat}; a mixed-model association test applies $G$ and $G^\top$ many times per trait, whereas a single association scan needs only one product, $G^\top w$~\cite{loh2015boltlmm,mbatchou2021regenie}.
In a \grg, $G$ is encoded via reachability in a directed acyclic graph~\cite{dehaas2025grg,dehaas2026grapp}, so a mutation shared by many haplotypes is stored once rather than once per carrier.
The leaves are haplotypes, each mutation is attached to a single node, and a haplotype carries every mutation whose node connects to its leaf, possibly along a path of length zero (Fig.~\ref{fig:grg-example}).
The \grg{}s considered here are \emph{multi-trees}: a node may have multiple parents, but at most one directed path connects any ordered pair of nodes, so propagated sums never count a haplotype twice for the same mutation~\cite{dehaas2025grg,dehaas2026grapp}.

\subsection{Genotype Products as Triangular Solves}
\label{sec:bg-triangular}
\label{sec:bg-blocks}

\mikado~\cite{li2026mikado} takes the adjacency matrix $A \in \{0,1\}^{N \times N}$ of the graph with node set $N$, where $A_{ij}=1$ indicates an edge from node $i$ to node $j$.
Once descendants are numbered before ancestors, $A$ is strictly lower triangular, so $T = (I-A)^{-1} = I + A + \cdots + A^{N-1}$ counts paths and, in a multi-tree, is the binary reachability matrix.
Given selectors $S \in \{0,1\}^{n \times N}$ for haplotype nodes and $M \in \{0,1\}^{m \times N}$ for mutation nodes, \mikado writes $G = ST^\top M^\top$, so the products become sparse triangular solves (\sptrsv) that form neither $T$ nor $G$~\cite{li2026mikado}:
\begin{equation}
  G^\top w = M(I-A)^{-1}S^\top w, \quad Gv = S(I-A)^{-\top}M^\top v.
  \label{eq:bg-genotype-products}
\end{equation}
The \emph{upward} product (\textsc{Up}) scatters haplotype weights, solves $(I-A)z=S^\top w$ by forward substitution, and gathers mutation values as $Mz$; the \emph{downward} product (\textsc{Down}) scatters mutation weights, solves $(I-A)^\top z=M^\top v$ by backward substitution, and gathers haplotype values as $Sz$.
For the solve, \mikado aggregates nodes into level sets $I_0, \ldots, I_{L-1}$ by height, defined as the length of the longest path to a leaf.
Every edge connects a higher level to a lower one, so with $b=S^\top w$ and $A_{k\ell}=A_{I_k,I_\ell}$, the forward substitution becomes $z_{I_k} = b_{I_k} + \sum_{\ell<k} A_{k\ell} z_{I_\ell}$.
Each summand is a sparse matrix-vector product (\spmv), and a block update starts once its source level is finalized~\cite{li2026mikado}.

\subsection{Principal Component Analysis and Krylov Eigensolver}
\label{sec:bg-pca}
\label{sec:bg-lanczos}

Combined, \textsc{Up} and \textsc{Down} yield the uncentered operator of iterative \pca, $\mathbf{\Tilde{K}}x = GDG^\top x$: an upward product, a diagonal scaling, and a downward product that never forms the sample-by-sample matrix~\cite{li2026mikado}.
The inverse-variance weights in $D$ standardize the variants, and centering with $C = I_n - \frac{1}{n} \mathbf{1}_n \mathbf{1}_n^\top$, which requires only vector reductions, produces $C\mathbf{\Tilde{K}}C$, denoted by $\mathbf{K} = C\mathbf{\Tilde{K}}C$ below.
The principal components (PCs) are the leading eigenvectors of $\mathbf{K}$, and an iterative eigensolver reaches them through repeated applications of this operator.
Power iteration reduces the error in component $j$ by only $\lambda_{j+1}/\lambda_j$ per step, so the closely spaced trailing eigenvalues in genotype data require thousands of iterations. The Lanczos method instead builds an orthonormal basis $Q_k = [q_1, \ldots, q_k]$ of the Krylov subspace generated by $\mathbf{K}$ and $q_1$, and jointly extracts all desired components from it~\cite{lanczos1950,parlett1998}.
In exact arithmetic, the symmetry of $\mathbf{K}$ implies that each new vector need only be orthogonalized against the previous two, giving $\beta_j q_{j+1} = \mathbf{K}q_j - \alpha_j q_j - \beta_{j-1} q_{j-1}$, where $\alpha_j = q_j^\top \mathbf{K} q_j$ and $\beta_j$ is the norm of the right-hand side.
The coefficients form a tridiagonal matrix $H_k$ whose eigenpairs $(\theta_i, s_i)$ yield Ritz pairs $(\theta_i, Q_k s_i)$ with residual norms $\beta_k \lvert e_k^\top s_i \rvert$, so convergence can be assessed without explicitly forming the eigenvector.
Therefore, each Lanczos step requires one operator application, vector updates, and inner products of length $n$, which correspond to global reductions in a distributed machine~\cite{swirydowicz2021lowsync}.
If the basis and the reductions remain with the operator, no vector of length $n$ crosses the host link at any step boundary.

\subsection{Wafer-Scale Execution}
\label{sec:bg-wse}

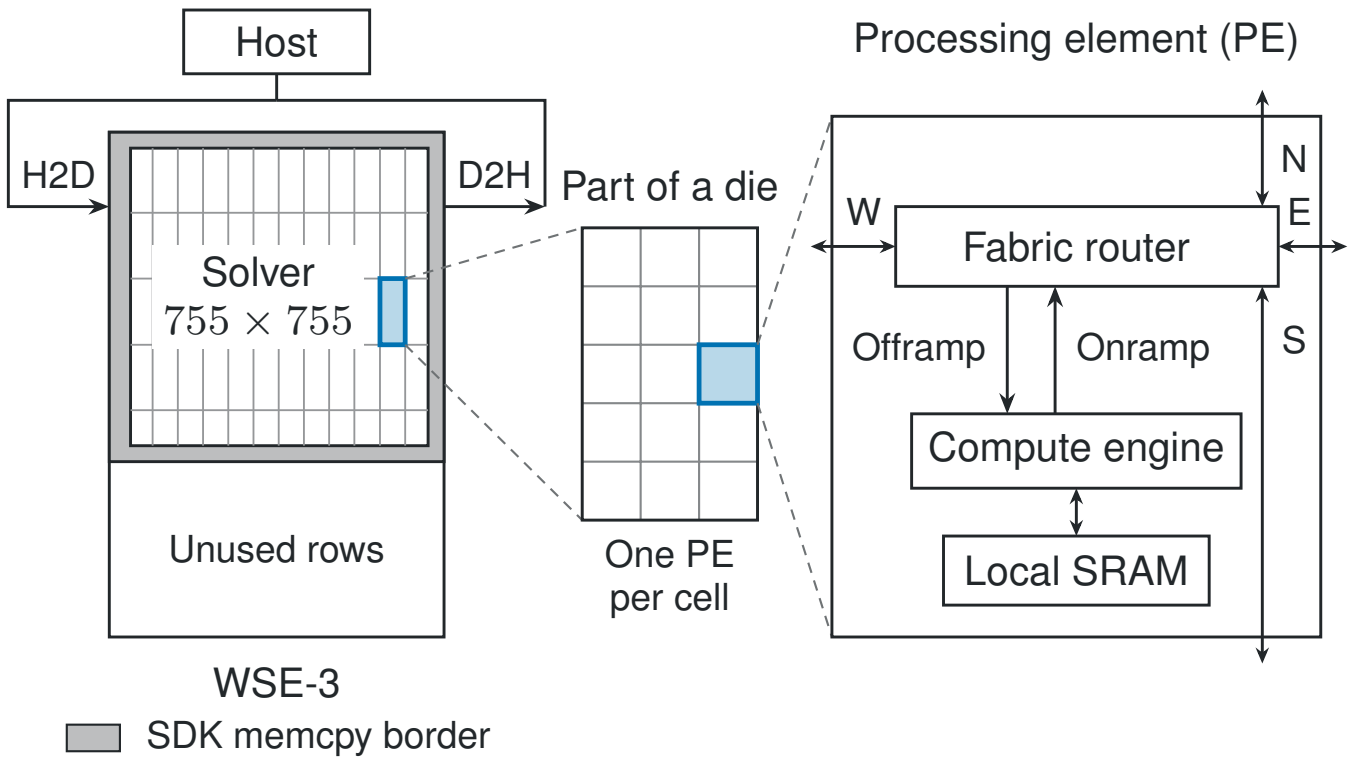
\begin{figure}[t]
  \centering
  \begingroup%
\definecolor{ink}{HTML}{22272A}%
\definecolor{selected}{HTML}{0072B2}%
\begin{tikzpicture}[
  x=1pt,y=1pt,inner sep=0pt,outer sep=0pt,text=ink,
  font=\fontfamily{phv}\fontsize{7.6}{9}\selectfont,
  line width=.55pt,draw=ink,
  tip/.style={-{Stealth[length=3.9pt,width=3pt]}},
  port/.style={{Stealth[length=3pt,width=2.5pt]}-{Stealth[length=3pt,width=2.5pt]}},
  label text/.style={font=\fontfamily{phv}\fontsize{7}{8}\selectfont},
  zoom/.style={draw=ink!65,line width=.4pt,dash pattern=on 2pt off 1.5pt},
  box/.style={draw=ink,fill=white},
  focus/.style={draw=selected,fill=selected!28,line width=.9pt}
]
  \draw (20,15) rectangle (83,110);
  \filldraw[fill=ink!30] (20,48) rectangle (83,110);
  \draw[box] (24,51) rectangle (80,107);
  \node[label text,align=center] at (51.5,31.5) {Unused rows};
  \node at (51.5,6.5) {WSE-3};
  \filldraw[fill=ink!30,line width=.4pt] (12,-6.5) rectangle (22,-1.5);
  \node[anchor=west,label text] at (27,-4) {SDK memcpy border};

  \begin{scope}[shift={(24,107)},x={56pt/755},y={-56pt/755}]
    \foreach \x in {56,120,184,248,312,376,440,504,568,633,697}
      \draw[ink!48,line width=.35pt] (\x,0) -- (\x,755);
    \foreach \y in {164,331,499,665}
      \draw[ink!48,line width=.35pt] (0,\y) -- (755,\y);
    \draw[focus] (633,331) rectangle (697,499);
    \coordinate (dieNE) at (697,331);
    \coordinate (dieSE) at (697,499);
  \end{scope}
  \node[fill=white,align=center,inner sep=2pt] at (48,79)
    {Solver\\$755 \times 755$};

  \node[box,minimum width=35pt,minimum height=12pt] (host) at (51.5,127) {Host};
  \draw (host.south) -- (51.5,116);
  \draw[tip] (51.5,116) -| (1,96) -- (20,96);
  \draw[tip] (83,96) -- (102,96);
  \draw (102,96) |- (51.5,116);
  \node[label text] at (10.5,102) {H2D};
  \node[label text] at (92.5,102) {D2H};

  \draw[zoom] (dieNE) -- (109,92);
  \draw[zoom] (dieSE) -- (109,37);
  \node at (125.5,100) {Part of a die};
  \begin{scope}[shift={(109,37)}]
    \draw[ink!55,line width=.4pt,step=11pt] (0,0) grid (33,55);
    \draw (0,0) rectangle (33,55);
    \draw[focus] (22,22) rectangle (33,33);
    \coordinate (peNE) at (33,33);
    \coordinate (peSE) at (33,22);
  \end{scope}
  \node[label text,align=center] at (125.5,26) {One PE\\per cell};
  \draw[zoom] (peNE) -- (156,113);
  \draw[zoom] (peSE) -- (156,15);

  \node at (202,127) {Processing element (PE)};
  \draw (156,15) rectangle (248,113);
  \draw[box] (168,81) rectangle (240,96);
  \node at (202,88.5) {Fabric router};
  \draw[port] (152,88.5) -- (168,88.5);
  \draw[port] (240,88.5) -- (253,88.5);
  \draw[port] (237,96) -- (237,118);
  \draw[port] (237,81) -- (237,10);
  \node[label text] at (162,95) {W};
  \node[label text] at (244,95) {E};
  \node[label text] at (243,105) {N};
  \node[label text] at (243,71) {S};
  \draw[box] (171,43) rectangle (233,57);
  \node at (202,50) {Compute engine};
  \draw[tip] (189,81) -- (189,57);
  \draw[tip] (198,57) -- (198,81);
  \node[label text,anchor=east] at (185,69) {Offramp};
  \node[label text,anchor=west] at (202,69) {Onramp};
  \draw[box] (177,21) rectangle (227,34);
  \node at (202,27.5) {Local SRAM};
  \draw[port] (202,34) -- (202,43);
\end{tikzpicture}%
\endgroup%
  \caption{A logical view of the CS-3. 
\ours uses a \mbox{$755\times755$} square. The host-to-device (H2D) and device-to-host (D2H) transfers share one link (\SI{8.88}{\giga\byte\per\second} plus \SI{0.26}{\milli\second} per round trip). The \pe-level model accounts for the slower link across die boundaries (Appendix~\ref{app:pemodel}).
  }
  \label{fig:cs3}
\end{figure}

The \wsethree is a single wafer-scale processor measuring 46,225\,mm$^2$~\cite{cerebrasWSE3}.
Fig.~\ref{fig:cs3} illustrates the relevant components of the chip.
Each \pe couples a fabric router, a compute engine, and \SI{48}{\kibi\byte} of local SRAM that stores both its code and data; \pes share no memory and communicate only through messages, which the router passes to its four neighbors (N, E, S, and W in Fig.~\ref{fig:cs3}) or to its own compute engine~\cite{cerebrasSDK,cerebrasMemory}.
Each message, called a \emph{wavelet}, carries 32 bits and travels on one of 24 virtual channels, called \emph{colors}~\cite{cerebrasSDK}.
The route of each color is configured at compile time, where a router either passes a wavelet to a neighbor or delivers it down the offramp, where its arrival can start a task on the compute engine.
The host uses the SDK's \texttt{memcpy} infrastructure to transfer data. The gray border in Fig.~\ref{fig:cs3} marks the \pes reserved for \texttt{memcpy} around the \mbox{$755\times755$} solver grid. On the full $762 \times 1172$ fabric, allowing for this border leaves at most $755 \times 1170 = 883{,}350$ \pes for a program~\cite{cerebrasSDK}.
The fabric spans many dies, and links across die boundaries are slower.
The indices, vectors, code, and buffers must fit in each \pe's memory, so the busiest \pe, not the aggregate capacity, determines whether a partition fits.

\section{Algorithms}
\label{sec:ours}
In \ours, each \emph{class} $q$ of graph nodes owns \pe row $q$ and \pe column $q$; a value is finalized on the diagonal \pe where the two meet, and a \emph{round} reduces along the row, broadcasts along the column, and scatter-adds into subsequent rows.

\subsection{Sparse Triangular Solve on the Mesh}
\label{sec:sptrsv}

In the \textsc{Up} solve $(I-A)z=b$~\cite{li2026mikado}, \ours computes $z_i=b_i+\sum_{j<i} A_{ij}z_j$ by distributing the sum across a row of \pes.
In practice, $z_j$ is usable only after every contribution to row $j$ has been summed, so the completed values must be transmitted from where they are produced to where they are used.
The depth of dependency determines the minimum number of sequential stages required.
On a GPU, each block can be streamed from device memory~\cite{li2026mikado}.
On the wafer, the graph resides in the SRAM of the \pes that use it, without requiring any global barrier.

\subsubsection{Data Layout}

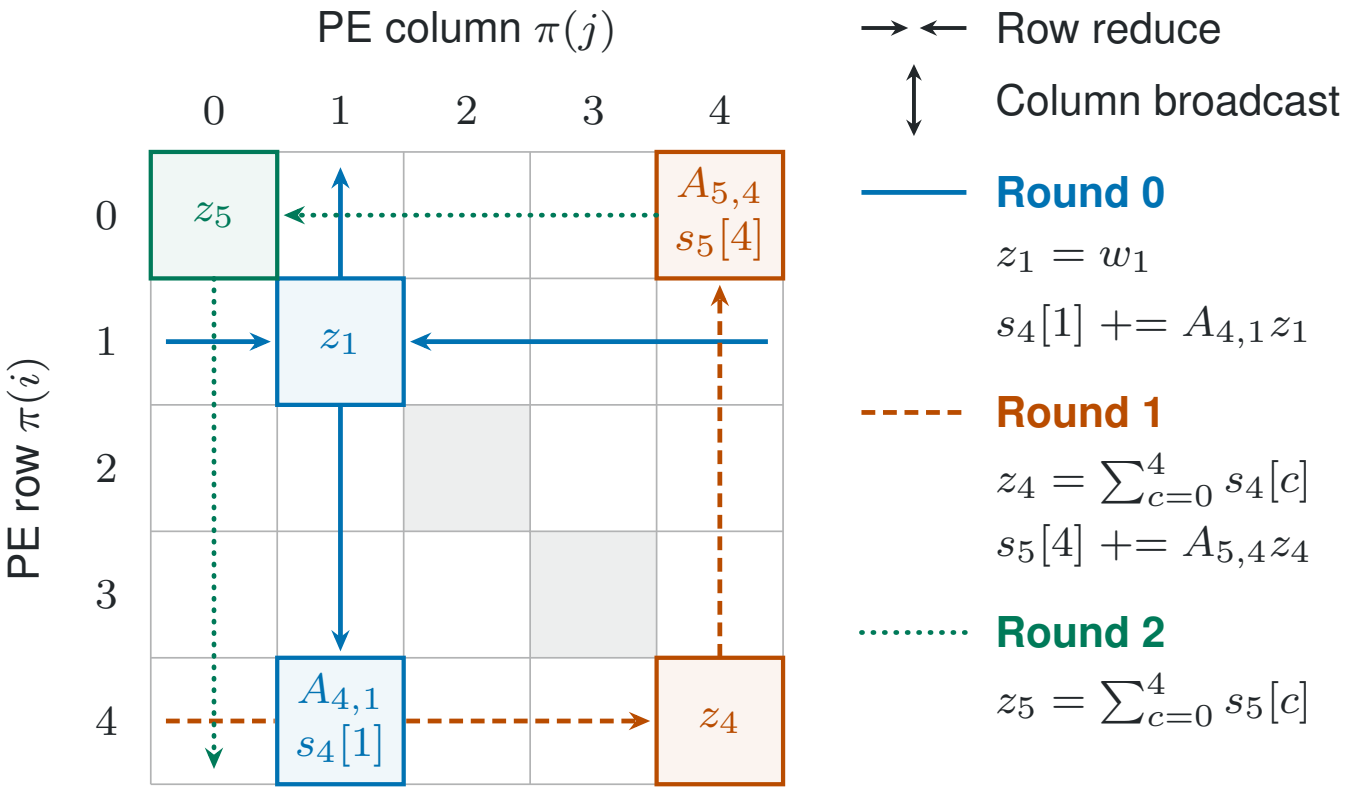
\begin{figure}[t]
  \centering
  \begingroup%
\definecolor{ink}{HTML}{22272A}%
\definecolor{roundzero}{HTML}{0072B2}%
\definecolor{roundone}{HTML}{B94C00}%
\definecolor{roundtwo}{HTML}{007A59}%
\begin{tikzpicture}[
  x=23.8pt,y=-23.8pt,inner sep=0pt,outer sep=0pt,text=ink,
  font=\fontfamily{phv}\fontsize{8}{9}\selectfont,
  flow/.style={line width=.9pt,-{Stealth[length=4pt,width=3.4pt]}},
  solidpath/.style={draw=roundzero,flow},
  dashpath/.style={draw=roundone,flow,dash pattern=on 2.6pt off 1.45pt},
  dotpath/.style={draw=roundtwo,flow,line cap=round,dash pattern=on .2pt off 1.95pt},
  item/.style={anchor=west},
  seq/.style={font=\fontfamily{phv}\fontsize{8}{9}\selectfont\bfseries}
]
  \foreach \i in {0,...,4} \fill[ink!8] (\i-.5,\i-.5) rectangle ++(1,1);
  \foreach \i in {-.5,.5,...,4.5} {
    \draw[ink!35,line width=.32pt] (\i,-.5) -- (\i,4.5) (-.5,\i) -- (4.5,\i);
  }
  \foreach \i in {0,...,4} {
    \node at (\i,-.83) {$\i$};
    \node at (-.85,\i) {$\i$};
  }
  \node at (2,-1.45) {PE column $\pi(j)$};
  \node[rotate=90] at (-1.47,2) {PE row $\pi(i)$};

  \foreach \x/\y/\cc/\val in {
    1/1/roundzero/{z_1},4/4/roundone/{z_4},0/0/roundtwo/{z_5}} {
    \draw[\cc,fill=\cc!6,line width=.8pt] (\x-.5,\y-.5) rectangle ++(1,1);
    \node[text=\cc] at (\x,\y) {$\val$};
  }
  \foreach \x/\y/\cc/\i/\j in {1/4/roundzero/4/1,4/0/roundone/5/4} {
    \draw[\cc,fill=\cc!6,line width=.8pt] (\x-.5,\y-.5) rectangle ++(1,1);
    \node[text=\cc] at (\x,\y-.21) {$A_{\i,\j}$};
    \node[text=\cc] at (\x,\y+.19) {$s_{\i}[\x]$};
  }

  \draw[solidpath] (-.38,1) -- (.45,1);
  \draw[solidpath] (4.38,1) -- (1.55,1);
  \draw[solidpath] (1,.5) -- (1,-.38);
  \draw[solidpath] (1,1.5) -- (1,3.45);
  \draw[dashpath] (-.38,4) -- (.48,4) (1.52,4) -- (3.45,4);
  \draw[dashpath] (4,3.5) -- (4,.55);
  \draw[dotpath] (3.5,0) -- (.55,0);
  \draw[dotpath] (0,.5) -- (0,4.38);

  \begin{scope}[shift={(5.12,-1.48)},draw=ink,line width=.73pt,>=Stealth]
    \draw[-{Stealth[length=3.25pt,width=2.9pt]}] (0,0) -- (.37,0);
    \draw[-{Stealth[length=3.25pt,width=2.9pt]}] (.83,0) -- (.46,0);
    \node[item] at (1.06,0) {Row reduce};
    \draw[{Stealth[length=3.1pt,width=2.9pt]}-{Stealth[length=3.1pt,width=2.9pt]}] (.415,.285) -- (.415,.855);
    \node[item] at (1.06,.57) {Column broadcast};
  \end{scope}

  \newcommand{\roundlegend}[6]{%
    \begin{scope}[shift={(5.12,#1)}]
      \draw[#3,-] (0,0) -- (.83,0);
      \node[seq,text=#2,item] at (1.06,0) {Round #4};
      \node[item] at (1.06,.53) {$#5$};
      \node[item] at (1.06,1.06) {#6};
    \end{scope}}
  \roundlegend{-.18}{roundzero}{solidpath}{0}{z_1=w_1}{$s_4[1]\mathrel{+}=A_{4,1}z_1$}
  \roundlegend{1.56}{roundone}{dashpath}{1}{z_4=\sum_{c=0}^{4}s_4[c]}{$s_5[4]\mathrel{+}=A_{5,4}z_4$}
  \roundlegend{3.3}{roundtwo}{dotpath}{2}{z_5=\sum_{c=0}^{4}s_5[c]}{}
\end{tikzpicture}%
\endgroup%
  \caption{%
The arrows trace one dependency path \mbox{$z_1\to z_4\to z_5$} in the full \textsc{Up} solve ($G^\top w$) for Fig.~\ref{fig:grg-example}, with cyclic placement $\pi(i)=i\bmod 5$. $\mathrm{PE}(\pi(i),c)$ holds the partial sum $s_i[c]$. The reductions also include $s_4[2]=w_2$ and $s_5[0]=w_0$ from paths omitted for clarity. \textsc{Down} ($Gv$) reuses each entry on the same \pe by broadcasting along rows and reducing along columns.}
  \label{fig:sptrsv-dataflow}
\end{figure}

Let the \pe grid be $p \times p$, and let $\pi$ assign every node to one of $p$ classes.
Entry $A_{ij}$ is stored on %
$\mathrm{PE}(\pi(i), \pi(j))$, in \pe row $\pi(i)$ and \pe column $\pi(j)$.
Because $\pi$ need not preserve node order, entries below the diagonal of $A$ can occupy both halves of the grid, so the solve requires the full square grid rather than just a triangular half.
The cyclic placement in Fig.~\ref{fig:sptrsv-dataflow}, for example, maps $A_{4,1}$ to $\mathrm{PE}(4,1)$ and $A_{5,4}$ to $\mathrm{PE}(0,4)$.
The partial sums of row $i$ then lie in \pe row $\pi(i)$, and every consumer of $z_i$ lies in \pe column $\pi(i)$.
The two meet at the diagonal $\mathrm{PE}(\pi(i), \pi(i))$, so each value is completed on the $\mathrm{PE}$ that distributes it.
Denote by $s_i[c]$ the partial sum that $\mathrm{PE}(\pi(i),c)$ accumulates from source class $c$.
If column $c$ contributes nothing to row $i$, then $s_i[c]=0$.
Before execution, the host groups rows by round and class into \emph{pieces} of up to 1,024 rows.
Processing a piece of class $q$ consists of three steps:
\begin{enumerate}
  \item \pes in row $q$ pack their partial sums from earlier pieces and add the entries of $b$ they hold. The row reduction gives $\mathrm{PE}(q,q)$ the sum $b_i+\sum_{c=0}^{p-1}s_i[c]$ for each row $i$ in the piece;
  \item $\mathrm{PE}(q,q)$ resolves any dependencies within the piece in row order, then broadcasts the finished piece up and down column $q$;
  \item $\mathrm{PE}(\pi(i),q)$ performs the scatter-add $s_i[q]\mathrel{+}=A_{ij}z_j$, where $q=\pi(j)$, for each nonzero $A_{ij}$ linking a broadcast value $z_j$ to row $i$ of a later piece.
\end{enumerate}
In round~0 of Fig.~\ref{fig:sptrsv-dataflow}, $\mathrm{PE}(4,1)$ accumulates $s_4[1]=A_{4,1}z_1=w_1$ and $\mathrm{PE}(4,2)$ accumulates $s_4[2]=A_{4,2}z_2=w_2$.
In round~1, the reduction along \pe row~4 finalizes $z_4=s_4[1]+s_4[2]=w_1+w_2$ on $\mathrm{PE}(4,4)$.
A single broadcast of $z_4$ then contributes to both $z_5$ and $z_6$ in Fig.~\ref{fig:grg-example}.
The column's \pes retain the values that are outputs.
Each \pe's accumulators hold one slot for every distinct row they touch, so memory grows with their local nonzeros, not with $N/p$.

\subsubsection{Data Schedule}

The solver preserves the pipelined wavefront of the GPU implementation~\cite{li2026mikado}, where a block $A_{k\ell}$ runs as soon as its source level $\ell$ is finalized, without a barrier in between.
In \ours, the \textit{event} is the arrival of a piece: it goes directly to the column \pes that read it, and each applies it to all subsequent levels in a single pass.
Each \pe adds into its own slots, and the row reduction combines them, so no atomic operations are required.
The host precomputes, for each row piece, how many column pieces each \pe must process before packing its partial sums. 
Because column pieces arrive in order, each \pe can check readiness with one local counter.
Row and column operations run as separate tasks, and the diagonal double-buffers pieces so that one is broadcast while the next is reduced.
Row $i$ is solved in round:
\begin{equation}
 r(i) = \max_{j : A_{ij} \neq 0} \bigl( r(j) + [\pi(j) \neq \pi(i)] \bigr),
 \label{eq:round}
\end{equation}
with $r(i) = 0$ for rows with no nonzeros in $A$.
Dependencies within a class do not advance the round.
The \grg solve sums all values over its inputs on a fixed, shallow graph that is identical for every product of a \pca or \gwas run.
The rows that finish together are known in advance, and \ours runs a static block schedule. 
Each piece moves as a single dense stream over fixed routes that match the \wse's routes, configured per color at compile time~\cite{cerebrasSDK}, and each \pe applies its share of the blocks as a local \spmv.

\subsection{Host-Side Planning}
\label{sec:plan}

\subsubsection{Graph Reduction}

The \textsc{Up} input $b = S^\top w$ is nonzero only on the $n$ sample rows, and the result is read only from the rows that contain mutations.
The host reduces the graph in three exact steps during planning.
These steps are applied in addition to the simplifications that GRGL already computes~\cite{dehaas2026grapp}.
Each non-sample row with a single input is an alias, and its consumers and mutations read from that input instead.
Each row that is neither a sample nor an output, with $d_{\text{in}}$ inputs and $d_{\text{out}}$ consumers, is folded so that its consumers take its inputs directly, when the change in edge count, $d_{\text{in}} d_{\text{out}} - d_{\text{in}} - d_{\text{out}}$, is at most the fill limit $F$.
Because the \grg is a multi-tree, every edge a fold adds is new, so $A$ remains binary.
Finally, the thin top of the reduced graph, whose levels add rounds but contribute little work, is collapsed.
The rows above a collapse level $c$ contain no samples, so they are rewritten to read the rows below directly, giving the same solution (Appendix~\ref{app:impl}).
Every top row moves to level $c+1$, and the solve takes $c+2$ rounds.
Entry $(i,j)$ of the rewritten rows counts the paths between nodes $i$ and $j$, so it remains binary in a multi-tree; the host collapses only when this introduces at most \SI{5}{\percent} more nonzeros.
By folding, the host eliminates intermediate values, so any internal node whose value is needed for analysis must be retained.
Even with more nonzeros, folding can speed up the upward solve because each eliminated node avoids a reduction and a broadcast, while each added edge requires only a local scatter-add.

\subsubsection{Placement}

The host computes $\pi$ for each row so that values travel only short distances to their consumers without concentrating their nonzeros on a few \pes; the best spread has a closed form, derived below.
Each dependency of row $i$ on $z_j$ ($A_{ij} \neq 0$) delays row $i$ by:
\begin{equation}
 L_0 + c_d \,\lvert \pi(i) - \pi(j) \rvert + c_a \, n_j(\pi(i))
 \label{eq:edge-cost}
\end{equation}
cycles, where $L_0$ is a fixed latency and $c_d = 4.59$ cycles per class is a router hop of the broadcast plus the per-class share of the two-phase reduce (Appendix~\ref{app:impl}), $c_a$ is the planner's cost of the scatter-add of one nonzero (16 to 18 cycles, Appendix~\ref{app:impl}), and $n_j(\pi(i))$ counts the nonzeros of $j$'s piece that land on $\mathrm{PE}(\pi(i), \pi(j))$.
The planner’s event model assigns each piece a ready time based on these costs plus the time required to stream its rows, and a heuristic minimizes the model’s makespan.
It treats edges between consecutive levels as critical, orders the rows by reverse Cuthill-McKee~\cite{cuthill1969,george1971} on the critical graph, and moves rows between classes, moving them farther for those that can wait longer without delaying the model's makespan, while keeping every level balanced.
Consequently, almost no edge between consecutive levels remains within a class, and the number of rounds equals the number of levels.

Clustering consumers near their source incurs a cost because it concentrates a piece's nonzeros on fewer \pes and increases the scatter-add term in Eq.~\eqref{eq:edge-cost}.
Every \pe of the grid stores nonzeros for the \grg{}s evaluated here: between 69 and 682 on Chromosome~21 and between 1,254 and 2,262 on Chromosome~1 at one million haplotypes.
If a piece's $E$ consumer nonzeros are distributed evenly across a \emph{window} of $w$ classes on each side of the source, the distance term is $c_d w$, whereas the scatter-add term is $c_a E / (2w)$. 
The sum is minimized when $w = \sqrt{c_a E / (2 c_d)}$.
Therefore, placement distributes each level across $\sqrt{2}\,\kappa w$ classes around its sources, with the scale $\kappa$ chosen according to the lane model, as shown in \secref{sec:model}.

\subsection{The \pca Operator}
\label{sec:pca-op}

Each step of an iterative analysis pays for every vector that leaves the accelerator. 
The \pca operator is therefore expressed as a single fused solve over one copy of the graph, and the eigensolver keeps its basis and vector operations on the wafer.

\subsubsection{Operator as One Solve}

Each eigensolver step applies $\mathbf{K}x = C G D G^\top C x$ (\secref{sec:bg-pca}).
For a \grg, $G D G^\top = S\, T^\top \Delta\, T\, S^\top$, where $T = (I-A)^{-1}$ and $\Delta = M^\top D M$.
Every mutation sits on a single node, so $\Delta$ is diagonal: $\Delta_k$ is the sum of the weights of the variants on node $k$, and no per-variant vector is formed.
The mutations on a node have the same carriers and therefore share one allele frequency $p_k$, which the host obtains from a single upward solve; with inverse-variance weights, $\Delta_k$ is the number of mutations on node $k$ divided by their variance. The uncentered product is computed as one forward solve with twice the number of rows of the reduced graph:
\begin{equation}
  \hat A = \begin{pmatrix} A & 0 \\ J \Delta & J A^\top J \end{pmatrix},
  \qquad
  (I - \hat A) \begin{pmatrix} z \\ u \end{pmatrix} = \begin{pmatrix} S^\top x \\ 0 \end{pmatrix},
  \label{eq:fused}
\end{equation}
where $J$ reverses the row order, so that $J A^\top J$ is again strictly lower triangular.
The first half gives $z = T S^\top x$, the second gives $u = J\,T^\top \Delta z$, and the result is read at the sample rows of the second half, $\tilde{\mathbf{K}}x = S J u$.
The eigensolver centers the starting vector and subtracts the mean of each product during projection, so for centered vectors ($Cx = x$) it applies $\mathbf{K}x = C S J u$.
Only the coupling block has entries other than one, one per mutation-carrying node, and only those values are stored.
The reverse half runs after the forward half, so no piece combines rows from both halves.
Each sample’s input and output share a home \pe and position, so the next application can reuse the result without a host transfer or host-side repacking.

The reverse half of Eq.~\eqref{eq:fused} reuses the forward nonzero tables by swapping source and destination on each \pe.
$\mathrm{PE}(4,1)$ of Fig.~\ref{fig:sptrsv-dataflow}, for example, receives node~4's value along row~4 in \textsc{Down} and uses $A_{4,1}$ to contribute to node~1's sum along column~1.
Partial sums are reduced down \pe columns, and finished values are broadcast along \pe rows. Every node keeps its \pe in both halves, so $\Delta z$ is formed where the forward half left $z$, and storing the graph once leaves room for the Lanczos basis and larger pieces.

\subsubsection{Eigensolver}

The inner products of the eigensolver, sums over the $n$ samples distributed across \pes, are calculated in batches as an all-reduce operation built into the solve itself, using two passes of row reduction and column broadcast that do not require new colors or queues.
Each power step applies $\mathbf{K}$, performs the necessary all-reduce of sums, and updates each sample on its own \pe, deflating against the components already found.
Lanczos stores each basis vector on the wafer, with one FP32 value per haplotype on its home \pe{}.
Exploiting the symmetry of $\mathbf{K}$, we first orthogonalize $\mathbf{K}q_j$ against $q_j$ and, when available, $q_{j-1}$, and then reorthogonalize against the full basis $Q_j$.
Compared with two full passes of classical Gram--Schmidt (CGS2)~\cite{giraud2005cgs2}, this reduces the number of basis inner products in the first pass from $j$ to at most two.
Each pass requires one all-reduce, and the second also yields $\beta_j$.
The \pes append $\alpha_j$ and $\beta_j$ to an on-chip history, which the host reads after each launch of up to 32 steps to solve the tridiagonal $H_k$ in double precision and test for convergence.
Every operation on the wafer is performed in single precision.

\subsubsection{Per-Chromosome \pca}

The \pca in this paper operates on one chromosome at a time.
For a resident chromosome $c$, the operator is $\mathbf{K}_c = C G_c D_c G_c^\top C$, whose eigenvectors generally differ from those of the genome-wide matrix $\mathbf{K} = \sum_c \mathbf{K}_c$.
The per-chromosome product is the building block of genome-wide computations, since $\mathbf{K}x = \sum_c \mathbf{K}_c x$. 
By summing over chromosomes, with one program and table load for each, we apply the genome-wide operator. 
By omitting one chromosome from the sum, we obtain the leave-one-chromosome-out operators used in a typical association model~\cite{loh2015boltlmm,mbatchou2021regenie}.
Per-chromosome components also reveal structure confined to a single chromosome, such as a large inversion~\cite{li2019lostruct}.

\section{Implementation on the \wsethree}
\label{sec:impl}
In this section, we map the \ours algorithm onto the CS-3, covering the cost of a round on its mesh, the host transfers and their link model, and the models and bounds that guide and explain a build.

\subsection{Row Reduce and the Cost of a Round}
\label{sec:impl-round}

\paragraph{Round Cost}

On the \wsethree, a chain hop in which a \pe adds and forwards costs 12.1 cycles, a hop that only passes through a router costs 2.07 cycles, and a scatter-add costs 15.0 cycles per nonzero.
Each \pe's compute engine processes about one wavelet per cycle across the streams it serves.
Ordinary \pes serve two streams per row element (their part of the row reduction and the broadcast they receive), and the diagonal and the segment leaders below serve three.
A round of $n_r$ rows per class therefore costs about $3n_r$ cycles on its busiest \pe, plus the chain latency, which dominates when $n_r$ is small.
Each half of a \pe row reduces toward the diagonal; a single chain would pay up to $p-1$ compute hops per round, so each half is divided into segments of $g$ \pes ($g$ odd, about $\sqrt{p}$; $g = 27$ at $p = 755$).
The members of a segment chain to its leader, and the leaders chain to the diagonal using a second pair of colors that crosses the members' routers but not their compute engines, following the two-phase reduce of Luczynski et al.~\cite{luczynski2024reduce}.
The fill latency drops from $12.1p$ cycles for a single chain to about $12g + (p/g)(12 + 2g)$.
The leaders and the diagonal merge their two incoming streams through a FIFO, and a second receive buffer lets the next piece arrive before the previous one is processed.
The solver also accepts any sparse lower-triangular matrix $L$ that fits in memory and has a nonzero diagonal. The host divides each equation by its diagonal entry.

\paragraph{Wafer Start}

Unless noted otherwise, single-solve builds of the final kernel start all \pes on a single wavelet sent across the wafer after a fixed wait of 16,384 cycles (\SI{0.022}{\milli\second}), eliminating variation in the host launch.
The kernel cycle counts exclude this wait, whereas end-to-end times include it.
Appendix~\ref{app:impl} describes the other start modes.

\paragraph{Capacity}
\label{sec:capacity}
The \pca operator, rather than the solve, fills a \pe: 44,400 bytes on Chromosome~1 at 400,000 haplotypes, and 47,760 of 49,152 bytes at one million haplotypes, leaving 1,392 bytes (\SI{2.8}{\percent}) and requiring 16-bit tables, two samples per \pe, and smaller pieces (Table~\ref{tab:datasets}, Appendix~\ref{app:impl}).
Per-\pe memory scales with the graph rather than the cohort (from 400,000 to one million haplotypes, the \grg edges of Chromosome~1 increase by 1.5$\times$ and its stored nonzeros by 1.4$\times$), so larger cohorts require more \pes.
The $755 \times 755$ grid uses \SI{65}{\percent} of the 883,350 available \pes; it is square because each class owns a \pe row and a \pe column that meet on the diagonal, and the transposed solve swaps them, so both directions run on a single copy of the tables.
The unused \pes contribute little to this kernel: 28 auxiliary \pe rows changed the upward solve by $-7.8$ to \SI{+3.4}{\percent} and cannot assist in the transposed direction (Appendix~\ref{app:impl}).
Per-\pe memory also rules out tiling the wafer with smaller squares: the largest chromosome fills \SI{97}{\percent} of it on this grid, and smaller grids were at most \SI{2.1}{\percent} faster on an earlier kernel.
Other layouts for the remaining \pes (Appendix~\ref{app:impl}) and tables spanning several wafers, required for graphs too large to fit on a single wafer, are left for future work.
The Lanczos basis shares this memory, so its build-time capacity (136 to 201 vectors at one million haplotypes) limits the number of steps. 
The runs here needed at most 192 on the simulated chromosomes and 288 on 1000 Genomes Chromosome 1.
Chromosomes are therefore processed one at a time, with one table load each (\SI{0.27}{\second} for the Chromosome~21 operator).

\subsection{Host Transfers and Link Model}
\label{sec:io}
\label{sec:io-model}

A workload is \emph{chip-bound} when its on-wafer kernel time is at least its amortized host transfer time per application.
The \grg tables of a chromosome are loaded once, and each query converts coordinates on the host and moves its vectors with the SDK's \texttt{memcpy}, distributed evenly across the \pes (Appendix~\ref{app:link}).
Let $t_1$ and $t_Q$ denote the modeled link time per product for individual and queued independent products, respectively.
Queuing allows the read-back of one product to overlap the input of the next.
For $B_{\text{in}}$ bytes in and $B_{\text{out}}$ bytes out, fitting on the 16 channels of the CS-3 gives, with times in ms, padded sizes in MB and rates in GB/s,
\begin{align*}
t_1 &\simeq A_1 + (B_{\text{in}}+B_{\text{out}})/R_1 \\
    &= 0.262 + (B_{\text{in}}+B_{\text{out}})/8.88, \\
t_Q &\simeq A_Q + \max(B_{\text{in}},B_{\text{out}})/R_Q \\
    &= 0.127 + \max(B_{\text{in}},B_{\text{out}})/8.76.
\end{align*}
Each independent host-driven query exchanges one vector each way per product, while the fused \pca operator shares intermediate data on the wafer, and the eigensolver reuses these vectors across stages.
Let $t_{\text{chip}}$ denote the kernel time, the cycle count at \SI{750}{\mega\hertz} of the build on which the transfers ran, and let $t_{\text{link}}$ denote $t_1$ or $t_Q$ with the kernel time excluded, so that $\gamma = t_{\text{link}}/t_{\text{chip}}$.
Crossing the link once every $k$ applications costs $t_{\text{link}}/k$ per application and is at most the kernel time once $k \ge \lceil \gamma \rceil$. 
The rule depends only on the link's fixed cost and rate and the kernel time, so it applies to any accelerator behind a host link.
If $A_1 > t_{\text{chip}}$, no vector layout can produce a single product that is bound by the chip, and queued products, which overlap their transfers only partially with the kernel, each take between $\max(t_Q, t_{\text{chip}})$ and $t_Q + t_{\text{chip}}$.

\subsection{Performance Models}
\label{sec:model}

Choosing a configuration relies on two cycle models that predict its cycle count before it is built, and lower bounds show how far a measurement is from the hardware’s limit.

\subsubsection{Lane Model}

The lane model, which selects the configuration, follows each \emph{lane}, the \pe row that reduces one class and through which the pieces of that class flow in order.
Each piece finishes when its last input has arrived and its lane is free, whichever occurs later.
The reduce of piece $t$, with $n_t$ rows, reaches the diagonal at:
\begin{equation}
  \begin{aligned}
    \mathrm{done}(t) &= \max\bigl( \mathrm{ready}(t) + c_L n_t + o_L, \\
                     &\qquad\quad \mathrm{done}(t^{-}) + o_T + \mathrm{cycle}(t) \bigr), \\
    \mathrm{cycle}(t) &= \max\bigl( c_T n_t + c_{\text{app}} a_{\text{lead}}(t), \\
                     &\qquad\quad (c_T - 1.04)\, n_t + c_{\text{app}} a_{\text{other}}(t) \bigr),
  \end{aligned}
  \label{eq:lane}
\end{equation}
$\mathrm{ready}(t)$ is the time when the last input of piece $t$ arrives: the latest, over the pieces it reads, of the end of their broadcast plus the edge cost of Eq.~\eqref{eq:edge-cost}.
The first argument of $\mathrm{done}$ applies when the piece waited for an input, at $c_L$ cycles per row and $o_L$ per piece; the second applies when the lane was still busy, in which case the piece follows the previous piece $t^{-}$ of the lane after $o_T$ cycles and takes $\mathrm{cycle}(t)$, the stream, and the scatter-add work $a_{\text{lead}}$, $a_{\text{other}}$ of the lane's busiest leader and busiest other \pe (Appendix~\ref{app:impl}).
The six constants $L_0$, $c_L$, $o_L$, $c_T$, $o_T$ and $c_{\text{app}}$ are fitted separately for each kernel and compiler, primarily to the times at which each round ends on each diagonal \pe, so that errors in different rounds cannot cancel out.
The optimal fill limit, collapse level, and window scale depend on the graph. The build tool reduces the graph at fill limits from 8 to 128, applies each reduction with $\kappa \in \{0.5, 1, 2, 4\}$, attempts to collapse, and uses the lane model to select among the feasible candidates.

\subsubsection{\pe Model}

The lane model is inexpensive enough to rank every candidate build in the search, but it abstracts each lane as a single queue. A second model therefore simulates every \pe in the grid as a discrete-event system, attributing the cycles of a build to the operations that incur them.
It steps each \pe's task program using the build's own tables, with costs taken from microbenchmarks and event logs inside single \pes, never from the total time of a solve (Appendix~\ref{app:pemodel}).

\subsubsection{Lower Bound}
To measure how far a launch is from the hardware limit, \ours bounds its cycles from below by assigning every cost a measured floor (Appendix~\ref{app:bounds}).
$P_1$ is the longest dependency path; $P \ge P_1$ is the longest path through the kernel's event graph for the given placement, with no contention; and $U$ holds for every class map, round, and piece size on a given reduced graph, its binding term being the $3N'/(p+1)$ stream words that some diagonal \pe must move per solve of a reduced graph with $N'$ rows.
Because the bounds assume that all \pes start together, the comparison also uses $P - D$, where $D$ is the largest starting spread.

\section{Evaluation}
\label{sec:evaluation}
In this section, we demonstrate that the resident solve is throughput-bound and owes much of its speed to host-side planning (\secref{sec:eval-bounds}), validate two performance models on held-out graphs (\secref{sec:eval-model}), compare complete products across the host link (\secref{sec:eval-io}), and examine repeated products within a resident eigensolver (\secref{sec:eval-app}).

\subsection{Experimental Setup}
\label{sec:eval-setup}
\label{sec:meth}

The wafer runs use the Neocortex CS-3 system at the Pittsburgh Supercomputing Center (PSC) with SDK~2.10, the standard power profile at \SI{750}{\mega\hertz}, and a $755 \times 755$ grid of \pes.
The GPU baseline uses the FP32 \mikado~\cite{li2026mikado} operator on a single NVIDIA GH200 at NCSA DeltaAI. The Grace CPU and Hopper GPU are connected by NVLink-C2C, and the system uses CUDA Toolkit~13.1.1, CUDA runtime~13.0, and CuPy~13.6.0.
Each chromosome runs on one GPU, as in the baseline's own evaluation, because its implementation stores the entire graph on a single GPU~\cite{li2026mikado}.
PyGRGL~\cite{dehaas2025grg} on one pinned AMD EPYC 9354P core provides the correctness reference (Appendix~\ref{app:baselines}); Appendix~\ref{app:extra} adds cuSPARSE for general triangular factors and a second GPU generation.

In Table~\ref{tab:datasets}, we summarize the input used for evaluation and validation.
The simulated cohorts consist of 400,000 haplotypes (Chromosomes~21 and~1) and one million haplotypes (500,000 diploid individuals).
They include equal numbers of individuals from the CEU, CHB, JPT, and YRI populations in the OutOfAfrica\_4J17 model in stdpopsim~\cite{adrion2020stdpopsim}, simulated with msprime~\cite{baumdicker2022msprime} over the full GRCh38 length.
Real biobank genotypes, such as those from All of Us, are accessible only within a secure cloud enclave without wafer-scale hardware~\cite{li2026mikado}, so these cohorts stand in for them, alongside the public high-coverage 1000 Genomes panel of 6,404 haplotypes~\cite{Auton2015,byrskabishop2022high}.

CS-3 runs use the final kernel and 16 \texttt{memcpy} channels; single solves start on the wafer, and operator and \pca runs start on the host, unless stated otherwise.
Cycles are reported as medians and timings as means with sample standard deviations over ten solves, except for the operator and general-factor comparisons, which report medians.

\begin{table}[t]
  \caption{Graph sizes and memory per \pe. $G$: materialized genotype matrix; Edges: \grg edges; Stored: nonzeros from the single-solve build after reduction and collapse (\secref{sec:plan}). Bytes per \pe, out of 49,152 on the $755 \times 755$ grid, are for the final single solve and for the one-copy \pca operator with a 136-vector Lanczos basis (320 for the 1000 Genomes panel).}
  \label{tab:datasets}
  \centering\footnotesize
  {\setlength{\tabcolsep}{3.5pt}
  \setlength{\aboverulesep}{0pt}
  \setlength{\belowrulesep}{0pt}
  \renewcommand{\arraystretch}{1.2}
  \rowcolors{3}{gray!20}{white}
  \begin{tabularx}{\columnwidth}{l r RRR RR}
    \toprule
    \hiderowcolors
          & Haplo- & nnz($G$) & Edges    & Stored & \multicolumn{2}{c}{Bytes per \pe} \\
    \cmidrule(l){6-7}
    Input & types  & ($10^9$) & ($10^6$)   & ($10^6$) & Solve & \pca \\
    \midrule
    \showrowcolors
    Chr.~21      & 400k  & 10.55 & 91.5  & 158.2 & 33,088 & 41,760 \\
    Chr.~1       & 400k  & 65.1  & 309.7 & 684.8 & 40,992 & 44,400 \\
    Chr.~1       & 1M    & 160.89      & 468.9 & 965.6 & 45,552 & 47,760 \\
    \midrule
    1000G Chr.~1 & 6,404 & 1.60  & 95.7        & 199.6       & 33,488 & 44,608 \\
    \bottomrule
  \end{tabularx}
  }
\end{table}

\paragraph{Use of Coding Agents}

Claude Code and ChatGPT Codex assisted with aspects of implementation and evaluation.
The triangular-solve formulation on the mesh, the static schedule, and the planning algorithms were designed by the authors.
The agents wrote and optimized parts of the Cerebras Software Language (\csl) kernel, including the \pca operator and eigensolver, the host-side planner, the analysis scripts, and the GPU baseline scripts.
Codex helped generate TikZ source figures.
The evaluation was designed by the authors, who also reviewed all AI-generated code and validated the kernels against independent double-precision references.

\subsection{Bound Analysis and Ablation of the Triangular Solve}
\label{sec:eval-sptrsv}
\label{sec:eval-bounds}
\label{sec:eval-ablation}
\label{sec:eval-prior}

The resident upward solve takes 44,130 cycles (\SI{0.059}{\milli\second}) on Chromosome~21 and 126,818 cycles (\SI{0.169}{\milli\second}) on Chromosome~1, with a second job of each build within \SI{0.1}{\percent}, and 46,316 cycles (\SI{0.062}{\milli\second}) on 1000 Genomes Chromosome~1, whose reduced graph has 4.3 million rows and six rounds.
Each of these solves takes 1.7 to 1.8$\times$ its bound $P$ for the given placement (\secref{sec:model}), and the operator and eigensolver launches in earlier builds take 1.7 to 1.9$\times$ theirs (Appendix~\ref{app:bounds}).
Depth and distance do not limit the solve.
In the launches in Table~\ref{tab:bounds} (Appendix~\ref{app:tables}), the dependency path $P_1$ accounts for less than a tenth of the measured cycles, because the reduced graphs are only 10 and 12 levels deep.
In contrast, setting the scatter-add cost to zero reduces $P$ by 39 and \SI{30}{\percent} on chromosomes~21 and~1, compared with 3 and \SI{17}{\percent} for the streaming words.
The remaining factor is not modeled; its likely sources are task switches of about 40 cycles, streams sharing a \pe's compute engine, scatter-adds that slow the streams, and router hops slower than the one-cycle floor.
Greater speed therefore requires cheaper scatter-adds and fewer stream words on the diagonal, rather than a shorter dependency path.

\begin{figure}[t]
  \centering
  \includegraphics[width=\columnwidth]{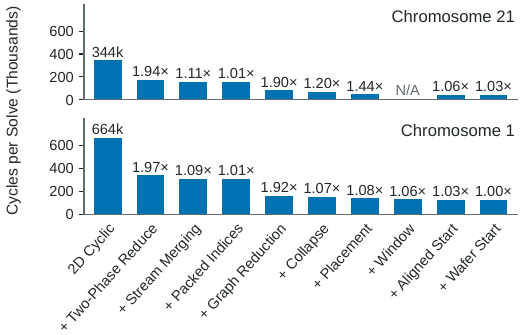}
  
\caption{Cycles per solve at 400,000 haplotypes (median of ten solves; 2D cyclic solver run once). Each variant adds one group of changes and is labeled with its factor relative to the previous one; packed indices include byte-offset addressing. Variants up to placement (Chromosome~1: window) start at the host's launch, the next adds the aligned wait, and the last starts on the wafer.}
  \label{fig:solve-ladder}
\end{figure}

In Fig.~\ref{fig:solve-ladder}, each variant adds one group of changes, moving from the 2D-cyclic solver (one reduction chain, one level per round, no graph reduction) to the final build; all were built with SDK~2.10 and run on the same day.
The two-phase row reduction gives the largest kernel gain, 1.9 and 2.0$\times$ on chromosomes~21 and~1, while the later kernel changes add only 1.1$\times$.
Graph reduction, collapse, and placement contribute 3.3$\times$ and 2.2$\times$, and the start and window account for the remainder, for 7.8$\times$ and 5.2$\times$ overall.
Graph reduction adds local arithmetic but reduces on-wafer communication. On Chromosome~1 at 400,000 haplotypes, reduction and collapse more than double the nonzeros (Table~\ref{tab:datasets}) yet halve kernel time.

The variants before graph reduction use a level-set mapping, which processes rows in level order cyclically across the \pes, one level per round.
Built with the final kernel, SDK, and wafer start, and run back-to-back with the final build, that mapping takes 3.5$\times$ as many cycles on Chromosome~21 (154,867 versus 44,154), 2.4$\times$ on Chromosome~1, and 2.6$\times$ on 1000 Genomes Chromosome~1, and it runs 2.1 to 2.5$\times$ its bound $P$, so it also leaves more potential improvement.
Because the link is responsible for the total time of a single solve (\secref{sec:eval-io}), both mappings take the same end-to-end time (4.1 versus \SI{4.0}{\milli\second} on Chromosome~21, with a barrier between the input transfer and the launch).

\subsection{Model Accuracy}
\label{sec:eval-model}

\begin{figure}[t]
  \centering
  \includegraphics[width=\columnwidth]{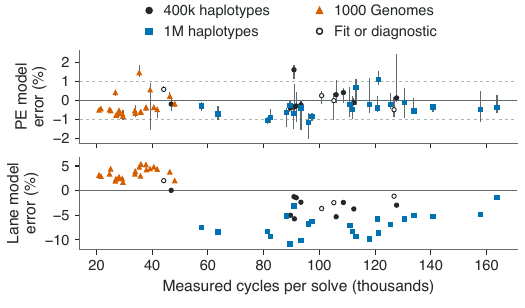}
  \caption{The error of the \pe-level (top) and lane (bottom) models against the median of ten solves, with whiskers from fastest to slowest; hollow marks fit or diagnose the \pe-level model, and the 44 held-out graphs were predicted before they ran on the final kernel (Table~\ref{tab:model}, Appendix~\ref{app:tables}).}
  \label{fig:model-error}
\end{figure}

The lane model in Eq.~\eqref{eq:lane} selected every solve configuration, and the \pe-level model accounts for where the cycles go; Fig.~\ref{fig:model-error} compares both against the chip.
Predictions for the 44 graphs of the one-million-haplotype cohort and 1000 Genomes were generated before any ran on the final kernel, and neither model was fitted to these graphs.
The \pe-level model is within 0.55 and \SI{0.56}{\percent} of them on average (at most 1.16 and \SI{1.45}{\percent}), and 40 of the 44 are within \SI{1}{\percent}, about as close as the chip repeats itself (a median spread of \SI{0.5}{\percent} over ten solves).
On the 400,000-haplotype graphs, the four builds that fit or diagnose it are within \SI{0.6}{\percent}, and ten unfit builds, scored once before the model was frozen, are within \SI{0.4}{\percent} on average (at most \SI{1.6}{\percent}).
The model predicts each eigensolver step as the measured operator time on that graph plus per-step overhead (all-reduces and vector updates) measured on the 400,000-haplotype builds.
Over 132 Lanczos steps and 44 power iteration steps at one million haplotypes, the predicted cycles differ by \SI{0.3}{\percent} on average and \SI{1.0}{\percent} at most (Appendix~\ref{app:pemodel}).

The lane model is within \SI{5.8}{\percent} (the mean is \SI{2.8}{\percent}) on the fourteen 400{,}000-haplotype builds shown in Fig.~\ref{fig:model-error}, but on the held-out graphs it underestimates the one-million-haplotype cohort by \SI{7.0}{\percent} on average (up to \SI{10.9}{\percent}) and overestimates 1000 Genomes by \SI{3.5}{\percent} (up to \SI{5.4}{\percent}).
Its predictions for the six builds of the level-set comparison are within \SI{4.4}{\percent}; on ten more chromosomes they are within \SI{5.8}{\percent} for our mapping and \SI{13.7}{\percent} for the level-set mapping. For nine builds of general triangular factors (\secref{sec:eval-app}), with constants fitted only on genotype graphs, they are within \SI{7.9}{\percent} on average (at most \SI{21.1}{\percent}).
The lane-level model ranks candidate builds, while the \pe-level model predicts their duration.

\subsection{The Host Link}
\label{sec:eval-io}

\begin{figure}[t]
  \centering
  \includegraphics[width=\columnwidth]{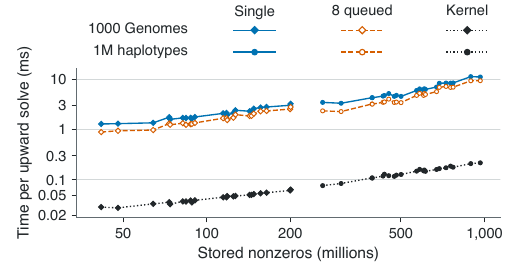}
 \caption{One upward solve in solver coordinates on each of the 44 one-million-haplotype and 1000 Genomes graphs, as a function of the nonzeros stored after graph reduction.
 The complete solve, including host packing and transfers, averages \SI{4.16}{\milli\second} when run one at a time and \SI{3.31}{\milli\second} with eight queued, compared to \SI{0.0944}{\milli\second} for the kernel.}
  \label{fig:e2e-chrom}
\end{figure}

An upward solve in solver coordinates returns one value per output node. A complete genotype product then maps these values to individual variants.
In solver coordinates, a host-driven upward solve on the CS-3 takes \SI{2.4}{\milli\second} on simulated Chromosome~21 and \SI{8.2}{\milli\second} on Chromosome~1 at 400,000 haplotypes (95\% half-widths of 0.1 and \SI{0.2}{\milli\second}).
On all 44 graphs of the one-million-haplotype cohort and 1000 Genomes (Fig.~\ref{fig:e2e-chrom}), the complete solve takes 36 to 53$\times$ the kernel; the link accounts for 68 to \SI{80}{\percent} of this time, and the kernel for at most \SI{2.8}{\percent}.
The fixed cost $A_1$ of \SI{0.262}{\milli\second} alone exceeds each of these kernel times, so no vector size makes any of these solves chip-bound.
Both host timings in the GH200 comparison include transfers and host processing, with inputs and outputs in genotype order.
The GH200 completes both directions faster on both simulated chromosomes and on 1000 Genomes Chromosome~21 (Table~\ref{tab:chr1-resident-queries}, Appendix~\ref{app:extra}).
For example, the simulated Chromosome~21 upward product takes \SI{1.88}{\milli\second} on the GH200, compared to \SI{2.87}{\milli\second} on the CS-3. 
The signed products matched PyGRGL exactly.
The link model predicts held-out transfers of earlier builds within \SI{5.2}{\percent} for single products and \SI{7.7}{\percent} for queued products, and averages \SI{8}{\percent} low for single products of the final builds (Appendix~\ref{app:link}).

\begin{figure}[t]
  \centering
  \includegraphics[width=\columnwidth]{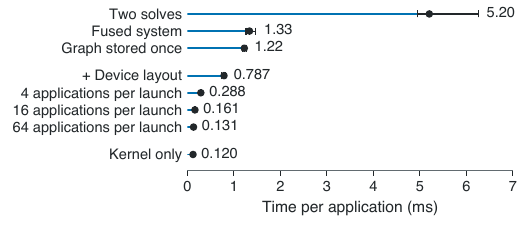}
  \caption{Per-application time of the \pca operator on Chromosome~21 (400,000 haplotypes). The first three rows include host packing and unpacking. The next four use device layout and transfer one input and one output per launch, even for 4, 16, or 64 dependent applications. The last row shows the kernel time without transfers, measured on the build used for 16 and 64 applications per launch. Points and bars show medians and ranges over ten trials. The first row sums the \textsc{Up} and \textsc{Down} statistics, excluding host scaling by $D$.}
  \label{fig:operator-amort}
\end{figure}

The \pca operator transfers one FP32 value per haplotype in each direction, so for a fixed cohort size its link time stays nearly constant while its kernel time grows with chromosome length.
The link-to-kernel time ratio $\gamma$ is 4.99 on Chromosome~21 and 1.76 on Chromosome~1 at 400,000 haplotypes, and 2.36 on Chromosome~1 at one million haplotypes.
Using the shortest measured transfers (Table~\ref{tab:io-roofline}), the operator is chip-bound at $\lceil\gamma\rceil =$ 5, 2, and 3 applications per round trip, respectively.
On Chromosome~21 (Fig.~\ref{fig:operator-amort}), fusing both directions in one launch removes the intermediate vector from the link, cutting one host-to-host application from \SI{5.2}{\milli\second} for two solves to \SI{1.3}{\milli\second} with separate edge tables and \SI{1.2}{\milli\second} with shared ones, at nearly the same kernel cycles (92,806 versus 95,775).
Once the vectors are in the device layout, one application takes \SI{0.787}{\milli\second}, including transfers but excluding host-side packing and unpacking.
Unlike independent applications, which can run in any order, dependent ones use each result as the next input.
Each of the 16 dependent applications per launch takes \SI{0.161}{\milli\second}, within 1.4$\times$ of the \SI{0.120}{\milli\second} kernel time.
Power iteration and single-vector Lanczos run 8 and 32 steps per launch, respectively.
The 96 Lanczos steps on Chromosome~21 take \SI{15.4}{\milli\second} with history readback, versus \SI{14.7}{\milli\second} of wafer cycles.

\subsection{PCA, Accuracy, and Comparison with GPUs}
\label{sec:eval-app}
\label{sec:eval-baselines}
\label{sec:eval-numerics}

\begin{figure}[t]
  \centering
  \includegraphics[width=\columnwidth]{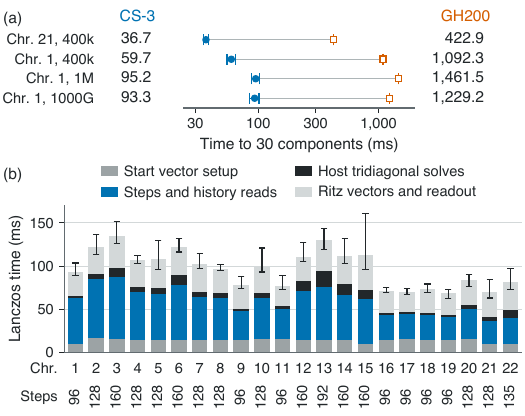}
  \caption{Compute time for 30 PCs with the graph resident.
(a) From the same start, Lanczos is $11.5$--$18.3\times$ faster on the CS-3 than on the GH200 across three simulated graphs (96 steps) and 1000 Genomes Chromosome~1 (256 steps); points show ten-run means and bars show one sample SD.
(b) CS-3 time by phase per chromosome at one million haplotypes, with a different random start per run (means; whiskers span ten runs; labels show median step counts).}
  \label{fig:pca-time}
\end{figure}

\begin{figure*}[t]
  \centering
  \includegraphics[width=\textwidth]{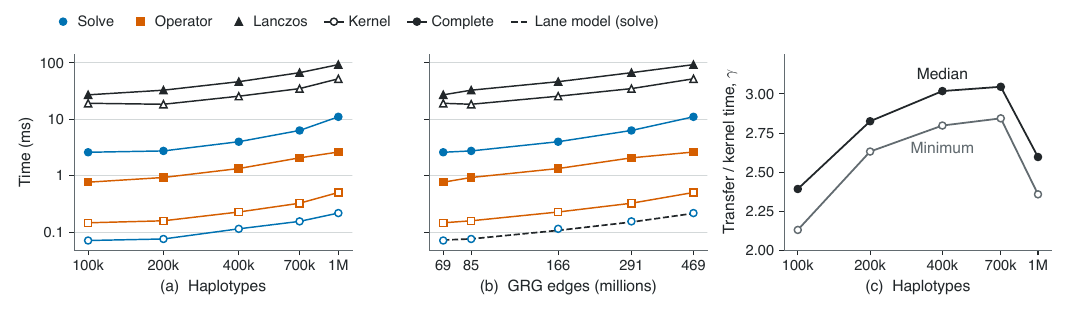}
  \caption{Chromosome~1 scaling on nested subsets of one million haplotypes. The 400k subset differs from the independently generated 400k graph.
  (a,b) The kernel and complete times by haplotype count and original edge count. Solve and operator kernels use median cycles over ten trials. Complete times use means for solves and medians for operators over ten trials. Lanczos times for 30 components average ten runs, with kernel times from replay cycles.
  (c) Operator $\gamma$ using minimum and median device-layout times over ten trials.}
  \label{fig:cohort-scaling}
\end{figure*}

Each run computes 30 PCs of $\mathbf{K} = CGDG^\top C$ per chromosome, with $D_{kk}=1/[2p_k(1-p_k)]$ for polymorphic variants and zero otherwise, unless noted.
Over the 22 chromosomes at one million haplotypes, with a different random start per run (Fig.~\ref{fig:pca-time}b), the median run takes \SI{96}{\milli\second} (per-chromosome medians of 68 to \SI{135}{\milli\second}) after a program load of 138 to \SI{147}{\second} per chromosome (the compiled kernel, separate from the table load).
The Chromosome~1 cohort sweep is in Fig.~\ref{fig:cohort-scaling}.
Power iteration on the same operator takes 25, 34, and 17$\times$ longer on chromosomes~21 and~1 and 1000 Genomes Chromosome~1, with relative residuals only near $10^{-3}$.

\paragraph{Lanczos from the Same Start Vector}

Both systems start from the same initial vector and use the same weights for each graph.
Both systems use FP32 graph and vector operations and an FP64 tridiagonal eigensolver.
Every 32 steps, they check whether all 30 estimated relative residuals are at most $10^{-6}$.
Each run is timed from start-vector transfer (on the CS-3, including its preparation) through delivery of 30 components to host memory (the SDK worker on the CS-3).
On both platforms, the ten runs stopped at 96 steps on each simulated graph and at 256 steps on 1000 Genomes Chromosome 1, so the ratios compare latency at equal step counts.
The mean GH200 time was $11.52\times$ and $18.31\times$ the CS-3 time on simulated chromosomes~21 and~1 at 400,000 haplotypes, $15.36\times$ on Chromosome~1 at one million haplotypes (Fig.~\ref{fig:pca-time}a), and $13.18\times$ on 1000 Genomes Chromosome~1 ($1229.21\pm2.04$ versus $93.26\pm8.44$\,ms).
Both devices retain the graph and basis; the wafer also reuses a single graph in both directions and keeps intermediate vectors on-chip. The ratios compare latency for a resident graph on one wafer and on one GPU.
Distributing the blocks within a GRG across multiple GPUs could, in principle, accelerate individual eigensolves, but Li et al.~\cite{li2026mikado} do not implement this, so the baseline uses a single GPU.
In ten separate synchronized 96-step profiles per simulated graph, \textsc{Up} and \textsc{Down} together accounted for 83.6\% and 92.9\% of GH200 execution time on chromosomes~21 and~1 at 400{,}000 haplotypes, respectively, and 94.6\% on Chromosome~1 at one million haplotypes.

\paragraph{Energy per \pca}

The CS-3 energy is estimated based on its maximum rated system power of \SI{27}{\kilo\watt}~\cite{cerebrasCS3system}.
A single 30-component \pca requires an estimated 1.0, 1.6, and \SI{2.6}{\kilo\joule} on chromosomes~21 and~1 at 400,000 haplotypes and Chromosome~1 at one million haplotypes, respectively, compared with measured GPU energies of 0.13, 0.43, and \SI{0.63}{\kilo\joule} for \mikado on the GH200.
On 1000 Genomes Chromosome 1, the corresponding figures are \SI{2.5}{\kilo\joule} and \SI{0.34}{\kilo\joule}. 
The whole-system CS-3 estimates at maximum rated power are roughly 4 to 7$\times$ the measured GH200 GPU-only energy per \pca.
On the three simulated graphs, they are 1.4 to 2.5$\times$ the measured energy of a full A100 node (Appendix~\ref{app:extra}).
Prior work on CS-3 training workload and manufacturer specification for inference indicates power consumption approximately \SI{11}{\percent} to \SI{15}{\percent} below rated power~\cite{cerebrasCS3system,golden2025wafer}.

\paragraph{One-Time Preparation}

Given a known configuration, preparing the graph (adjacency, reduction, collapse, and placement) took \SI{742}{\second} on Chromosome~21 and \SI{5112}{\second} on the one-million-haplotype Chromosome~1, versus \SI{226}{\second} and \SI{1789}{\second} for \mikado's conversion.
Counting the program build, host plan, and load, the additional preparation on the latter graph is repaid after about 3,400 to 3,800 \pca runs, each saving \SI{1.37}{\second}.

\paragraph{General Triangular Factors}

On the CS-3, we solved IC(0) factors of five SuiteSparse matrices and the full factorization of a $300 \times 300$ 2D Laplacian, nine cases ranging from 2 to 3,180 rounds, each verified against double precision (Appendix~\ref{app:extra}).
The kernel took 18,136 to 2,767,610 cycles, varied within \SI{0.02}{\percent} between jobs, and ran at 1.6 to 2.6$\times$ its bound $P$ on the SuiteSparse factors where $P$ was computed (4.5 on the Laplacian).
Compared with a GPU cuSPARSE solve, the kernel is faster when the vectors are resident, but with the CS-3 host link included, the wafer wins only for the longest-running kernels, e.g., the Laplacian (Appendix~\ref{app:extra}).

\paragraph{Numerical Accuracy}

The solve uses FP32 only for addition, so the upward solve with $w = \mathbf{1}$ returns exact carrier counts for all $n < 2^{24}$, and the results repeat bit-for-bit.
The available double-precision checks place CS-3 eigenvalues within $3.6 \times 10^{-7}$ of ARPACK's for the same operator.
Relative residuals are at most $1.0 \times 10^{-6}$ for 400,000 haplotypes with standardized weights.
Residuals at one million haplotypes can exceed $10^{-6}$.
They reach $1.1 \times 10^{-6}$ in the fixed-start Chromosome~1 run with standardized weights, and up to $1.4 \times 10^{-6}$ in 7 of the 22 runs weighted by mutation count ($D=I$).
Double-precision residuals for the same-start comparison include the ten GH200 runs and the final CS-3 run per graph (Appendices~\ref{app:extra} and~\ref{app:tables}).

\section{Related Work}
\label{sec:related-work}
Early uses of the \wse beyond machine learning were nearest-neighbor problems, such as BiCGStab on a regular mesh~\cite{rocki2020stencil}, stencils~\cite{jacquelin2022stencil}, FFTs~\cite{orenesvera2023fft}, Monte Carlo transport~\cite{tramm2024mc} and molecular dynamics~\cite{santos2024md}; compilers now generate such codes~\cite{stawinoga2026mlir,gianinazzi2025spada}, and mesh collectives have been optimized~\cite{luczynski2024reduce}, including the two-phase reduce that \ours uses in every round.
Unstructured sparse primitives are more recent, including hypersparse and arbitrary-pattern \spmv~\cite{cerebrasSDK,renschler2026spmv}, streamed \spmm and SDDMM limited by host transfers~\cite{shah2026spmm}, and preliminary work on a level-set \sptrsv for algebraic multigrid~\cite{taylor2026phdforum}.
Graph traversals determine their frontier only at runtime~\cite{kepner2011graph}.
Azul and Quartz~\cite{azul,golden2025quartz} implement triangular solves as fine-grained dataflow with one message per row, emitted when its last input arrives, and a study of the Tenstorrent Wormhole spatial accelerator~\cite{taylor2026wormhole} composes stencil, reduction, and vector kernels into a Jacobi-preconditioned conjugate-gradient method.
By contrast, \ours uses a host-planned static block schedule instead of per-row events and keeps the Lanczos basis, vector updates, and reductions on the wafer, while the host checks convergence every 32 steps.

GPU triangular solves~\cite{naumov2011sptrsv,cusparse} build on level scheduling~\cite{anderson1989sptrsv}; synchronization-free approaches replace its level barrier with per-row dependency counter~\cite{liu2016syncfree,su2020capellini}, and \mikado specializes this approach to \grg{}s~\cite{li2026mikado}.
In distributed memory, the closest analogues are the fold and expand of 2D-partitioned breadth-first search~\cite{yoo2005bfs,buluc2011bfs} and sparse direct solvers, whose diagonal-block owner reduces along its process row and broadcasts along its column~\cite{liu2018sptrsv}; 3D variants trade memory for communication~\cite{sao2019sptrsv3d,liu2023sptrsv}.
These solvers schedule work at run time and send about one message per block, whereas \ours fixes the order and row classes on the host, streams pieces along fixed routes, and stores the graph once, because \pe memory, not communication, limits the cohort.

In population genomics, tree sequences~\cite{kelleher2019tsinfer}, ancestral recombination graphs~\cite{zhang2023argneedle}, and the positional Burrows-Wheeler transform~\cite{durbin2014pbwt} also compress cohorts. 
Relatedness products, randomized \pca, and mixed models now run on tree sequences~\cite{lehmann2026grm,lee2026tslmm}, and \grg tools compute exact products with $G$~\cite{dehaas2025grg,dehaas2026grapp}, all on CPUs.
Building on sparse linear algebra formulations of long-read assembly~\cite{guidi2021dibella,guidi2022elba}, \mikado moved \grg products to GPUs by reformulating the traversal as a sparse triangular solve~\cite{li2026mikado}.

EIGENSTRAT established \pca as the standard correction for stratification~\cite{price2006eigenstrat}; later methods use restarted Arnoldi~\cite{abraham2017flashpca2,prive2018bigsnpr}, randomization~\cite{halko2011,galinsky2016fastpca,bose2019terapca,chang2015plink2}, expectation maximization~\cite{agrawal2020propca}, out-of-core passes~\cite{li2023pcaone}, and mixed models add iterative solves per trait~\cite{loh2015boltlmm,mbatchou2021regenie}.
Each spends most of its time in products with $G$ and $G^\top$, the kernel that this paper accelerates.

\section{Conclusion}
\label{sec:conclusion}
Genotype matrix–vector products remain communication-bound even after graph compression substantially reduces arithmetic and data movement.
In this work, we demonstrate that the compressed graph fits in the on-chip memory of a wafer-scale processor and that a static block schedule based on row reduction and column broadcasting solves the resulting triangular system in \SI{0.169}{\milli\second} for the largest human chromosome at 400,000 haplotypes, within 1.8 times a lower bound determined by throughput rather than depth.
The solve owes much of its speed to host-side planning, 3.3$\times$ on Chromosome~21 and 2.2$\times$ on Chromosome~1, and a per-\pe model predicts the solve time of 44 held-out graphs with a maximum error of \SI{1.5}{\percent}.
The kernel takes less time than the fixed cost of a host round trip, so host transfers dominate isolated genotype products on the CS-3, where the GH200 is faster.
By keeping intermediate vectors on the wafer across Lanczos iterations, \ours amortizes these transfers and achieves faster end-to-end \pca performance.
Computing 30 principal components of Chromosome~1 takes \SI{59.7}{\milli\second} for 400,000 haplotypes and \SI{95.2}{\milli\second} for one million haplotypes, which is $18.3\times$ and $15.4\times$ faster, respectively, than \mikado on a GH200 using the same starting vector.
On 1000 Genomes Chromosome 1, the speedup is $13.2\times$.
The next step is to extend this work to PCA using block Lanczos and mixed-model association, which requires conjugate gradients over the same operator.

Notably, the design choices behind the result do not depend on this wafer generation.
Placing data so that reductions and broadcasts follow mesh rows and columns, scheduling statically when the dependency graph is fixed, balancing travel distance against load concentration, and moving iteration to the data carry over to other spatial architectures with distributed memory.
These results support offering wafer-scale accelerators in cloud environments that host biobank data.

\ifanonymous
\else
\section*{Artifact Availability}
\label{sec:artifacts}
\ours is available at \url{https://github.com/CornellHPC/Kakuro}.

\fi

\ifanonymous\else
\section*{Acknowledgment}
This material is based on work supported by the National Science Foundation under Grant IIS-2435801.
This work used Neocortex at the Pittsburgh Supercomputing Center (PSC) and DeltaAI at the National Center for Supercomputing Applications (NCSA) through allocation CIS251351 from the Advanced Cyberinfrastructure Coordination Ecosystem: Services \& Support (ACCESS) program, which is supported by U.S. National Science Foundation grants \#2138259, \#2138286, \#2138307, \#2137603, and \#2138296.
This research used resources from the National Energy Research Scientific Computing Center, a DOE Office of Science user facility supported by the Office of Science of the U.S. Department of Energy under Contract No. DE-AC02-05CH11231, using NERSC award ASCR-ERCAP0030076.
The authors wish to thank Irene Simó Muñoz, Víctor Kamel, and Sergiu Sanielevici for their feedback on the manuscript.
\fi

\bibliographystyle{IEEEtran}
\bibliography{refs}

\clearpage
\appendices

\section{Implementation Details}
\label{app:impl}

\paragraph{Kernel Language and Value Storage}

The kernels are written per \pe in the Cerebras Software Language (\csl)~\cite{cerebrasSDK}.
The general lower-triangular solve stores a value for every nonzero, \SI{4}{\byte} per edge, whereas the \pca operator stores values only for its coupling block (\secref{sec:pca-op}).

\paragraph{Hop and Stream Costs}

Two microbenchmarks measure the hop, stream, and scatter-add costs of the models.
The first sends wavelets east along one \pe row to a turnaround \pe and back, timed on the first \pe's own clock, which avoids clock alignment. 
Over distances of 1 to 31 \pes with every \pe adding and forwarding, half the slope gives the cost of one hop.
One run over 31 \pes with only the routers forwarding gives the router-hop cost.
The second measures a single operation on the center \pe of a $3 \times 3$ grid over 1,024 elements, with its neighbors as sources and sinks, for one to three streams and for scatter-add.
Byte-offset addressing in the \texttt{@map} callback reduces scatter-add to 15.0 cycles per nonzero, compared with 17.0 with element indices.
Each stream element costs 1.20, 2.10, and 3.10 cycles for one, two, and three streams on a \pe, and the distance cost in Eq.~\eqref{eq:edge-cost} is $c_d = 2.07 + 2.07 + 12.1/g$ cycles per class.

\paragraph{Collapse}

Rows are split at a collapse level $c$ into bottom rows ($\text{lo}$) and top rows ($\text{hi}$), giving:
\begin{equation}
 A = \begin{pmatrix} A_{\text{lo},\text{lo}} & 0 \\ A_{\text{hi},\text{lo}} & A_{\text{hi},\text{hi}} \end{pmatrix},
 \qquad
 A' = \begin{pmatrix} A_{\text{lo},\text{lo}} & 0 \\ (I - A_{\text{hi},\text{hi}})^{-1} A_{\text{hi},\text{lo}} & 0 \end{pmatrix}.
 \label{eq:collapse}
\end{equation}
The top rows contain no samples, so $z_\text{hi} = (I - A_{\text{hi},\text{hi}})^{-1} A_{\text{hi},\text{lo}} z_\text{lo}$, and $A'$ gives the same solution.

\paragraph{Start Modes}

The host's launch reaches the \pes in a wave that is the same in every run, the last \pe starting about 3,500 cycles after the first. The aligned host launch adds a position-dependent wait of at most about 3,500 cycles, which lines up the start times.
In the wafer start, the launch only arms each \pe; 16,384 cycles later, the corner \pe sends a wavelet east along its \pe row and up every \pe column, and each \pe starts when the wavelet arrives, after its aligned wait.
Every \pe records the arrival, and the driver checks in every run that each \pe is armed on time.
Relative to the aligned host launch, the wafer start shortens the Chromosome~21 solve by \SI{2.6}{\percent} (from 45,297 to 44,124 cycles) and leaves Chromosome~1 unchanged (126,685 to 126,781 cycles).

\paragraph{Memory per \pe}
\label{app:pca}
\label{app:capacity}

One million haplotypes reach the capacity of a \pe, requiring 16-bit tables and two samples per \pe in the operator.
The timed operator runs use 512-row pieces in 47,760 bytes on Chromosome~1; 768-row pieces do not fit the final kernel.
On an earlier kernel, 512-row and 384-row pieces took 7.8 and \SI{15.7}{\percent} more cycles per application than 768-row pieces; the final single solve at one million haplotypes uses 45,552 bytes with 1,024-row pieces.
Of each \pe's memory, the task table takes \SI{1}{\kilo\byte} and the code \SI{9.9}{\kilo\byte} for a single solve or \SI{16.8}{\kilo\byte} for the one-copy operator with Lanczos; the build sizes the pieces so that tables and buffers fill the rest.
The \pca operator fits on all 22 chromosomes at one million haplotypes, with 1,024-row pieces on chromosomes~14 and~19 to~22, 512-row pieces on chromosomes~1 and~2, and 768-row pieces on the others.
If a graph does not fit even with smaller pieces, the build fails before anything runs; nothing spills to the host, so such a graph needs more \pes or several wafers.
The Lanczos basis is sized at build time for the steps each chromosome needs: 136 vectors on 16 chromosomes, 161 on chromosomes~3, 6, 12, and~15, 201 on chromosomes~13 and~14 at one million haplotypes, and 320 on 1000 Genomes Chromosome~1.
A basis of $n$ vectors allows $n-1$ steps, and with two samples per \pe, each vector takes 12 bytes, so a larger basis leaves less room for pieces.
The square $755 \times 755$ grid, whose program is built and loaded for each chromosome (138 to \SI{147}{\second} per load at one million haplotypes), uses only \SI{28}{\giga\byte} of the wafer’s \SI{44}{\giga\byte} of SRAM, so the whole genome does not fit.

\paragraph{Unused \pes}
\label{app:unused}

The square grid leaves 313,325 of the 883,350 available \pes unused.
A rectangular $755 \times 1170$ layout with separate row and column class counts would use all of them but lengthen communication along \pe columns; it has not been built.
On an earlier kernel, we added 28 auxiliary \pe rows ($755 \times 783$ \pes, \SI{67}{\percent} of those available) that take over part of the row reduction, so each solver \pe serves at most two streams instead of three.
Compared with the fastest square build of each 400,000-haplotype chromosome from the same aligned start, they shortened the upward solve by 1.9 to \SI{7.8}{\percent} on chromosomes~1 to~11 but lengthened it by \SI{3.4}{\percent} on Chromosome~21, a smaller graph where the longer reduction path likely outweighs the saved work.
They cannot help the transposed solve, which reduces along \pe columns and would require auxiliary columns, but the grid already spans all 755 columns.
On an earlier kernel, smaller square grids were at most \SI{2.1}{\percent} faster and, at even smaller dimensions, up to \SI{23}{\percent} slower; the largest chromosomes already occupy about \SI{97}{\percent} of the \pe memory at $755 \times 755$, so the grid cannot shrink for them.
Both layouts, as well as a second workload placed on the unused \pes, are left for future work.

\paragraph{Lane Model Details}

The lane model assigns each busy lane the scatter-add work of its busiest \pe, about $c_a E / (2w)$, but no distance cost, so for dense rounds on a dense graph it favors the widest window that fits in memory.
Each segment leader, such as the diagonal, serves three streams per row, and every other \pe in the lane serves two, which saves about one cycle per row (1.04, as shown in~\eqref{eq:lane}).
The terms $a_{\text{lead}}(t)$ and $a_{\text{other}}(t)$ are the scatter-add cycles of the busiest leader and the busiest other \pe as the round's column pieces arrive, $c_a$ per nonzero plus about 257 per column piece, shared among the lane's pieces of the round in proportion to their rows; $c_{\text{app}}$ scales them because a scatter-add running alongside streams is slower than one running alone.
The model includes, for each class's final broadcast, the column traversal and the fixed cost of processing the received piece.
The final kernel’s constants, except for $L_0$, were refitted using four hardware runs.
The model has no term for the start mode, so it predicts the same time for the aligned host launch and the wafer start.
The planner's $c_a$ in~\eqref{eq:edge-cost} was 16 to 18 cycles in the placements used here, compared with 15.0 measured on the final kernel; placing again at the final kernel's rate changes the modeled solve time by less than \SI{1}{\percent}.

\section{Lower Bounds}
\label{app:bounds}
Each launch in Table~\ref{tab:bounds} takes 1.7 to 1.9 times its bound \(P\), and the dependency path is much shorter, so the work on the busiest \pes, not the depth of the graph, limits the solve.

\paragraph{Definition}

Every cost is set to a minimum: one cycle per \pe hop and per word on a link, one cycle per stream word on a \pe, and, for the scatter-add, the packing, and the fixed cost of each task, the shortest time measured with the loop alone or, where it cannot run alone, in the kernel’s event log.
On path $P_1$, row $i$ waits for each input $j$ for $2\lvert \pi(i) - \pi(j) \rvert$ hops and one scatter-add.
The event graph of $P$ records every wait of the \pe program from launch to the last scatter-add, so $P$ is at least $P_1$ and at least the busiest \pe's own work.
The diagonal of a class moves about three words per row of the class, two for the reduce and one for the broadcast, which gives the binding term of $U$. 
The stored-once operator makes two passes, forward and transposed, and thus moves twice as many words.
Let $r$ denote the number of previously computed components in power iteration.
Each eigensolver step adds its all-reduces, each consisting of two one-piece passes over the solve's routes: $r + 4$ words per power step and, per Lanczos step at iteration $j$, $\min(j, 2) + 4$ and $j + 4$ words. Runs of several launches chain the bounds of their steps.

\paragraph{Bounds of Every Launch}

\begin{figure}[t]
  \centering
  \includegraphics[width=\columnwidth]{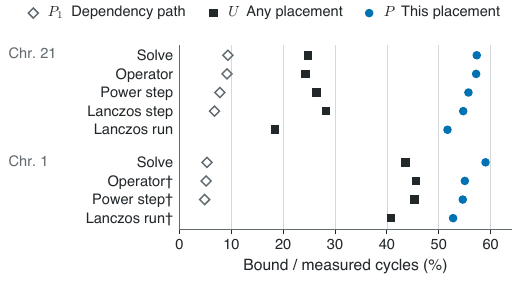}
  \caption{Bounds of \secref{sec:model} as a share of the measured cycles: $P$ (event graph for this placement), $U$ (all placements), and $P_1$ (dependency path). Each measurement is the median of ten solves, or the fastest of 3 launches for the operator and steps, on earlier builds started at the aligned host launch; the final wafer-start solves take about 1.8 times their $P$. The Lanczos step is $j = 64$, and the run covers all 96 steps of a 30-component \pca. No $P_1$ was recorded for the full runs. $^\dagger$Different reduction of Chromosome~1 (768-row pieces).}
  \label{fig:bounds}
\end{figure}

The launches, from a single solve to a full Lanczos run, come from earlier builds and begin at the aligned host launch, and $P$ accounts for 52 to \SI{59}{\percent} of their measured cycles (Fig.~\ref{fig:bounds}, Table~\ref{tab:bounds}); the solves took 46,918 and 130,919 cycles, 10.7 and 18.9 times the dependency path $P_1$.
Event logs show that most of the critical path is spent in communication.
On builds with logging (host launches of an earlier kernel, \SI{5}{\percent} to \SI{9}{\percent} slower), a solve spends 55 and \SI{66}{\percent} of its critical path on chromosomes~21 and~1 in row reduction and column broadcast, 31 and \SI{23}{\percent} in scatter-adds, packing, and the local solve, and the remainder in task code.
On Chromosome~1, the stream words of the busiest operator \pe lie within \SI{0.4}{\percent} of $U$, so no other placement could lower the bound by more than $P/U = 1.21$ for the operator and 1.36 for the solve, compared with 2.35 and 2.31 on Chromosome~21.
Of $U$, only the evenly distributed work and the longest chain, at most 1,906 cycles, would hold for any machine that applies one update per cycle per \pe; the rest is specific to this dataflow on the reduced graph.
The bounds are conservative because, in every \pe of every logged launch, across more than two billion events, no event occurred earlier than its time in $P$.

\paragraph{Dependence on the Floor Costs}

The floor costs move the ratios in both directions. Raising the router hop from one cycle to its typical 2.07 reduces the ratios to $P$ in Table~\ref{tab:bounds} (1.69 to 1.93) to 1.54 to 1.74, while omitting costs from the bounded run's own event log lowers $P$ and increases the ratios to 1.91 and 1.78 for the two solves and up to 2.98 for the Chromosome~21 launches.

\section{The \pe-Level Model}
\label{app:pemodel}

The \pe-level model replays each \pe's task program using the build's own tables, with costs taken only from microbenchmarks and intervals within single \pes in hardware event logs, never from total solve times.
It processes each \pe through packing, two-phase reduction, local solving, broadcasting, and scatter-add, using credit-based links, a compute engine shared by up to three streams and the task code, and slower links across die boundaries.
Each \pe starts at its measured time after the host's launch wave or after the start wavelet and its aligned wait (Appendix~\ref{app:impl}), and, like the hardware counter, the simulation reports the largest end-minus-start time across the \pes.
The final kernel’s eigensolver steps are predicted as the measured operator launch plus the step costs measured on the 400,000-haplotype builds.

\section{Host Link Model}
\label{app:link}

For each query, the host packs haplotype weights into graph-row slots, expands mutation rows for \textsc{Up}, and groups variants by graph-row for \textsc{Down}.
The link, not the kernel, determines single-product time.
Even at the host port's full \SI{100}{\giga\bit\per\second} line rate, reading back one \textsc{Up} result takes at least \SI{0.73}{\milli\second} on Chromosome~21 and \SI{3.1}{\milli\second} on Chromosome~1, compared with final-kernel solve times of 0.059 and \SI{0.169}{\milli\second}, during which the port could return at most 0.184 and 0.528 million FP32 words.

\paragraph{Fit and Validation}

The link model predicts held-out transfers from earlier builds within \SI{5.2}{\percent} for single products and \SI{7.7}{\percent} for queued products.
Both fits use relative least squares on the shortest of repeated transfers; only the single-product fit subtracts the kernel time, during which neither transfer can overlap.
The single-product fit uses ten transfers in and out, across nine sizes from 3.2 to \SI{95}{\mega\byte}, for upward solves and operator applications, and the queued fit uses eight independent upward solves in flight.
The largest error on the fitted transfers is \SI{11.1}{\percent} (single) and \SI{11.9}{\percent} (queued). The held-out errors come from six single transfers and three queued solves from other builds, a later job, one million haplotypes, and the 1000 Genomes graph.
In the final builds of the 44 held-out graphs, the single-product model averages \SI{7.5}{\percent} low (at most \SI{20.7}{\percent}), and the queued model is within \SI{2.5}{\percent} on average (at most \SI{7.2}{\percent}).
The errors of the fitted single products follow the job rather than its size, being high in Chromosome~21 and low in Chromosome~1, and the five queued operator transfers lie between the two bounds of \secref{sec:io-model}.
The timed transfers use \texttt{memcpy} because a path that bypasses it was measured to run at the same rate per channel, and a streaming build that starts each solve as soon as its input arrives is no faster.
Every fitted and held-out transfer comes from builds started at the host's launch.
For a single solve started on the wafer, the \SI{0.022}{\milli\second} wait is added to $A_1$ (\SI{0.262}{\milli\second}); on the 1000 Genomes graph, the final build spends \SI{2.17}{\milli\second} outside the kernel, compared with \SI{2.15}{\milli\second} for the earlier build.

\paragraph{Transfer Layout and {\upshape\textsc{Down}} Grouping}

Even transfer layouts and grouped \textsc{Down} inputs each shorten complete queries severalfold.
Distributing each class's inputs and outputs across its \pe row and column, instead of using a layout that left some \pes with several times the average number of words (to which \texttt{memcpy} pads every \pe), reduced one complete solve from 5.1 to \SI{2.1}{\milli\second} on Chromosome~21 and from 14.4 to \SI{7.2}{\milli\second} on Chromosome~1 (minima over back-to-back jobs, both started at the host's launch), with the kernel within \SI{0.3}{\percent} on Chromosome~21.
In \textsc{Down} ($Gv$), several variants can map to the same input slot, so grouping the mapping by slot once and accumulating each new vector's weights into a reusable buffer reduced the median complete-query time from 14.0 to \SI{3.3}{\milli\second} on Chromosome~21 and from 164.1 to \SI{14.0}{\milli\second} on Chromosome~1; its setup costs of 0.022 and \SI{0.27}{\second} were recovered after 3 and 2 calls, respectively.
The host still requires a median of \SI{7.0}{\milli\second} on Chromosome~1 to sum the input weights into the graph-row slots, which adds to \textsc{Down} latency.

\paragraph{Crossover Size and Roofline}

\begin{figure}[t]
  \centering
  \includegraphics[width=\columnwidth]{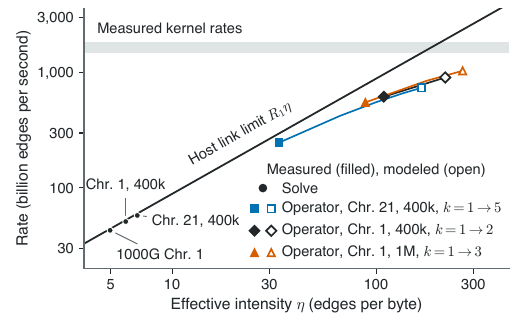}
  \caption{Roofline of the host link for the workloads in Table~\ref{tab:io-roofline}. The effective intensity $\eta$ counts the fixed transfer cost as bytes, the diagonal is the roof $R_1\eta$, and the gray band spans the measured kernel rates; rates count original \grg edges, twice per operator application. Each line from a filled operator symbol shows the effect of amortizing its transfer. The open symbols are model estimates with $k = \lceil\gamma\rceil$ applications per transfer (5, 2, and 3 for Chromosome~21, Chromosome~1, and the one-million-haplotype Chromosome~1), where the amortized link time is at most the kernel time.}
  \label{fig:link-roofline}
\end{figure}

The roofline shows the factor $\gamma$ from \secref{sec:io-model} as each workload's distance from its ridge.
For one application, the link time equals the kernel time at the vector size $B^* = (t_{\text{chip}} - A_1) R_1$.
For the operator, $B^*$ does not exist on Chromosome~21, where $A_1$ exceeds the kernel time, and it is about \SI{0.9}{\mega\byte} on Chromosome~1 and \SI{2.2}{\mega\byte} at one million haplotypes, compared with 3.2 and \SI{8.0}{\mega\byte} transferred.
During the Lanczos recurrence, the host reads the step history ($B_{\text{hist}}$ bytes) after each launch of $k$ steps, adding $(A_1 + B_{\text{hist}}/R_1)/k$ of transfer time per step.
The start vector, the final Ritz coefficients, and the component readout are transferred separately.
In roofline form~\cite{williams2009roofline}, a workload that processes $N_{\text{app}}$ nonzeros per application (the graph's edges for a solve, twice that for the operator) has effective intensity $\eta = N_{\text{app}}/(R_1 t_{\text{link}})$ nonzeros per byte, which treats the fixed cost as bytes so that every workload lies under the single roof $R_1 \eta$.
The ridge of a kernel is $\eta^* = F_{\text{chip}}/R_1$, where $F_{\text{chip}} = N_{\text{app}}/t_{\text{chip}}$ is its measured rate, and each workload lies to the left of its ridge by exactly $\gamma$ (Fig.~\ref{fig:link-roofline} and Table~\ref{tab:io-roofline}).

\begin{table}[t]
\caption{Runtime per product on the final builds over 16 \texttt{memcpy} channels, with bytes in plus out including padding; single solves start on the wafer, and operators launch from the host. Transfer time is the shortest of ten repeated products in the device layout minus the median kernel time; $\gamma$ is transfer over kernel, and $k = \lceil\gamma\rceil$ applications per transfer reduce the transfer time per application to at most the kernel time. 1000G: 1000 Genomes.}
  \label{tab:io-roofline}
  \centering\footnotesize
  {\setlength{\tabcolsep}{3.5pt}
  \setlength{\aboverulesep}{0pt}
  \setlength{\belowrulesep}{0pt}
  \renewcommand{\arraystretch}{1.2}
  \rowcolors{3}{gray!20}{white}
  \begin{tabularx}{\columnwidth}{l l r RR rr}
    \toprule
    \hiderowcolors
            &       & In + out & Kernel & Transfer &          &     \\
    Product & Graph & (MB)     & (ms)   & (ms) & $\gamma$ & $k$ \\
    \midrule
    \showrowcolors
    Solve    & Chr.~21      & 1.60 + 9.12  & 0.059 & 1.526 & 25.9 & 26 \\
    Solve    & Chr.~1       & 1.60 + 38.76 & 0.169 & 5.886 & 34.8 & 35 \\
    Solve    & 1000G Chr.~1 & 0.03 + 15.96 & 0.062 & 2.169 & 35.1 & 36 \\
    \midrule
    Operator & Chr.~21      & 1.60 + 1.60  & 0.124 & 0.617 & 4.99 & 5 \\
    Operator & Chr.~1       & 1.60 + 1.60  & 0.362 & 0.639 & 1.76 & 2 \\
    Operator & Chr.~1, 1M   & 4.01 + 4.01  & 0.505 & 1.192 & 2.36 & 3 \\
    \bottomrule
  \end{tabularx}
  }
\end{table}

\section{Additional Measurements}
\label{app:extra}

\paragraph{Complete Solves and Queries}

Queuing eight solves shortens each complete solve but leaves it far above the kernel time.
Eight queued upward solves take 1.7 and \SI{7.1}{\milli\second} each on chromosomes~21 and~1; a downward solve takes 3.0 and \SI{10.0}{\milli\second} when run individually, and 1.8 and \SI{8.0}{\milli\second} when queued.
On 1000 Genomes Chromosome 1, the upward solve takes \SI{3.0}{\milli\second} when run individually and \SI{2.5}{\milli\second} when queued, mostly due to reading and unpacking about \SI{16}{\mega\byte}.
Over the 22 chromosomes of the one-million-haplotype cohort, each solve takes 3.3 to \SI{11.2}{\milli\second} upward and 3.4 to \SI{12.6}{\milli\second} downward, and across the 22 chromosomes of 1000 Genomes it takes 1.3 to 3.2 and 1.5 to \SI{4.5}{\milli\second}, respectively.

\paragraph{Operator Forms}

The stored-once operator gains through the link, not through the kernel.
On the wafer, the fused system takes \SI{11}{\percent} and \SI{6}{\percent} more cycles than the two solves on chromosomes~21 and~1 (105,892 versus 95,775; 273,940 versus 257,349), and storing the graph once reduces these to 92,806 and 271,413 cycles, respectively.
Per application, host-to-host time on Chromosome~1 decreases from 19.4 to \SI{1.5}{\milli\second} (12.9 times; Chromosome~21 in \secref{sec:eval-io}).
Eight queued independent applications, including host packing and unpacking, take 0.42 instead of \SI{3.6}{\milli\second} each on Chromosome~21 and 0.51 instead of \SI{16.2}{\milli\second} on Chromosome~1, because the intermediate vector no longer crosses the link.

\paragraph{Batches of Right-Hand Sides}

Block Lanczos, randomized \pca, and multi-trait association apply the operator to multiple vectors.
The host can prepare all inputs of independent applications in advance and queue them or send them in batches.
On Chromosome~21, queuing eight batches of four vectors takes \SI{0.31}{\milli\second} per application of the stored-once operator, including host packing and unpacking.

Each result of dependent applications (Fig.~\ref{fig:operator-amort}) supplies the next input on the wafer. In device layout, each application takes \SI{0.288}{\milli\second} with four per launch and \SI{0.131}{\milli\second} with 64, the latter within \SI{10}{\percent} of that build's \SI{0.120}{\milli\second} kernel time.

\paragraph{Single-Product Timing}

For each direction, we cycle through three signed vectors in the original graph order after a warm-up call, and a round averages the three product times.
Both platforms reproduce the independent PyGRGL outputs exactly, and the GH200 also returns zero for an independent zero input.
For 1000 Genomes Chromosome 21, we reconstructed the GPU operator from the unreduced adjacency and mutation map and verified all 1,002,752 carrier counts.
Table~\ref{tab:chr1-resident-queries} uses grouped \textsc{Down} packing, with the CS-3 host thread count chosen by timing the input pack (16, 32, and 16 threads in table order); timing the output gather instead (16, 8, and 4 threads) gives 3.25, 21.44, and \SI{2.42}{\milli\second} in the CS-3 host column of the \textsc{Down} rows.
The GH200 was faster for all six host-to-host products with either policy.

\begin{table}[t]
  \caption{Resident FP32 products in ms, mean $\pm$ sample SD across ten rounds.
  The two host columns include transfers and host processing.
  GH200 device times use CUDA events with resident vectors.
  Simulated cohorts have 400,000 haplotypes and 1000 Genomes has 6,404.}
  \label{tab:chr1-resident-queries}
  \centering\footnotesize
  {\setlength{\tabcolsep}{2pt}
  \setlength{\aboverulesep}{0pt}
  \setlength{\belowrulesep}{0pt}
  \renewcommand{\arraystretch}{1.2}
  \rowcolors{2}{gray!20}{white}
  \begin{tabularx}{\columnwidth}{@{}Lrrr@{}}
    \toprule
    \hiderowcolors
    Graph & GH200 device & GH200 host & CS-3 host \\
    \midrule
    \showrowcolors
    \multicolumn{4}{l}{\textsc{Up} ($G^\top w$)}\\
    Chr.~21 & $1.74\pm0.01$ & $1.88\pm0.03$ & $2.87\pm0.12$ \\
    Chr.~1 & $4.66\pm0.02$ & $5.42\pm0.05$ & $8.94\pm0.14$ \\
    1000G Chr.~21 & $0.64\pm0.01$ & $0.72\pm0.01$ & $1.43\pm0.01$ \\
    \midrule
    \multicolumn{4}{l}{\textsc{Down} ($Gv$)}\\
    Chr.~21 & $2.044\pm0.003$ & $2.10\pm0.01$ & $3.33\pm0.11$ \\
    Chr.~1 & $6.14\pm0.01$ & $6.30\pm0.02$ & $14.22\pm0.36$ \\
    1000G Chr.~21 & $0.82\pm0.01$ & $1.04\pm0.01$ & $1.57\pm0.04$ \\
    \bottomrule
  \end{tabularx}
  }
\end{table}

\paragraph{Energy and One-Time Costs}

In the order of Fig.~\ref{fig:pca-time}a, the GH200 device energy counter (NVML) recorded 133, 432, 628, and \SI{338}{\joule} per \pca, averaged over each ten-run batch, including between-run checks.
The CS-3 runtime multiplied by its rated \SI{27}{\kilo\watt}~\cite{cerebrasCS3system} gives 0.99, 1.61, 2.57, and \SI{2.52}{\kilo\joule}.
These rated system estimates and GPU-only readings have different measurement boundaries, so they cannot establish equal-power throughput or relative system efficiency; the A100 comparison below matches the boundaries but still relies on rated CS-3 power.
Given a known configuration, wafer preprocessing took 742 and \SI{5112}{\second} for simulated Chromosome~21 at 400,000 haplotypes and Chromosome~1 at one million haplotypes, versus 226 and \SI{1789}{\second} for the \mikado conversions.
The wafer search on Chromosome~21 took \SI{5494}{\second}.
The wafer program build took 16 to 25 minutes at one million haplotypes, host planning about 3 minutes, and program loading 138 to \SI{147}{\second} across the 22 chromosomes.
The initial GH200 load and capture on Chromosome~1 at one million haplotypes took \SI{153.10}{\second}.
Over ten fresh processes per simulated graph, GH200 load and capture took $2.85\pm0.17$\,s on Chromosome~21 and $7.70\pm0.90$\,s on Chromosome~1 at 400,000 haplotypes, and $7.46\pm0.12$\,s on Chromosome~1 at one million haplotypes, excluding graph conversion.
On an A100, loading the \mikado graph took 5 to \SI{14}{\second}.
On simulated Chromosome~1 at one million haplotypes, the CS-3 saves \SI{1.37}{\second} per resident \pca.
For an additional setup cost $\Delta T>0$, the CS-3 recovers that time after $\lceil\Delta T/(t_{\rm GPU}-t_{\rm CS3})\rceil$ resident analyses of the same graph.
Given the times above (CS-3: preprocessing, build, host plan, and load; GH200: conversion and the \SI{7.46}{\second} load), $\Delta T$ is about 4600 to \SI{5100}{\second}, recovered after about 3,400 to 3,800 \pca runs, or 320,000 to 360,000 operator applications.
Counts of this size arise in mixed-model association, which applies the operator hundreds of times per solve for every trait and held-out chromosome~\cite{loh2015boltlmm,mbatchou2021regenie,li2026mikado} in cohorts that record many traits per participant~\cite{bycroft2018ukb}.
Preparation therefore pays off for graphs analyzed many times, the common case for biobanks, because a cohort is unchanged between data releases, which arrive every one to two years~\cite{allofus2024,allofusCDR}, and within a release the same graph serves every trait, method, and reanalysis.

\paragraph{Power Iteration and Lanczos Basis Size}

Power iteration needs thousands of steps and stalls at a relative residual of $10^{-3}$, and a flat spectrum requires a larger Lanczos basis.
Power iteration advances to the next component when the relative change in the Rayleigh quotient is at most $10^{-6}$.
With the operator resident on the wafer, computing 30 components required 3,480 to 5,392 steps on Chromosome~21 and 3,520 to 5,632 steps on Chromosome~1, with mean times of \SI{0.89}{\second} and \SI{1.99}{\second}, respectively, over ten runs.
The corresponding relative residuals were $1.2 \times 10^{-3}$ and $1.1 \times 10^{-3}$, with eigenvalue errors of up to $5.3 \times 10^{-3}$.
On 1000 Genomes Chromosome~1, a Lanczos basis with capacity for 320 vectors returned all 30 components in 256 to 288 steps and \SI{0.098}{\second}, whereas a basis with 136 vectors missed the target for several components.
Power iteration took between 8,024 and 11,496 steps and \SI{1.71}{\second}, with eigenvalue errors up to $4.2 \times 10^{-3}$ and residuals of $1.4 \times 10^{-3}$.

\paragraph{Driver-Generated Starts and Reproducibility}

Using driver-generated starts, the CS-3 takes 35.8 and \SI{58.8}{\milli\second} on simulated chromosomes~21 and~1 at 400,000 haplotypes (96 steps), and \SI{98.4}{\milli\second} on 1000 Genomes Chromosome~1 (256 to 288 steps).
On simulated Chromosome~1 at one million haplotypes, a run takes \SI{92.9}{\milli\second}, including \SI{28}{\milli\second} for assembly and readout.

For Lanczos on Chromosome~1, job-to-job differences result from host transfers rather than from the wafer itself.
The job medians agree within \SI{1.4}{\percent} at 400,000 haplotypes (58.4 to \SI{59.2}{\milli\second}) and within \SI{1.5}{\percent} at one million haplotypes (91.6 to \SI{92.9}{\milli\second}), and the SD between job medians is less than one-fifth and about one-eighth of the SD within a job, respectively. 
The cycles per step agree within \SI{0.03}{\percent}, and the upload of the start vector and the readout of the components together account for 83 and \SI{105}{\percent} of the difference at 400,000 and one million haplotypes, respectively.

\paragraph{Orthogonality}

The loss of basis orthogonality is assessed separately from the residuals of the returned eigenpairs.
In floating-point arithmetic, the three-term recurrence loses orthogonality as Ritz values converge~\cite{paige1972}.
The eigensolver therefore reorthogonalizes against the full basis at each step.
A variant of the wafer kernel with a single full-basis projection broke down at step 27 on Chromosome~21 with standardized weights.
Because the wafer's summation order was not instrumented, we evaluated the two-pass scheme of \secref{sec:pca-op} over 96 steps without restart.
Both variants used FP32 vector arithmetic and evaluated $Q^\top Q$ in FP64. The A100 computed operator products in FP32, while the host emulation rounded FP64 products to FP32.
On all three simulated graphs, $\max|Q^\top Q-I|$ remained below $2.1\times10^{-7}$ with tree-ordered sums on the A100 and increased to between $2.2\times10^{-6}$ and $1.7\times10^{-5}$ with sequential single-precision sums on the host, primarily within the first 32 steps.
In a separate 135-step host emulation on the 400,000-haplotype graphs, the maximum relative errors in the leading 30 eigenvalues across both weightings were below $1.3 \times 10^{-7}$ on Chromosome~1 and $6.1 \times 10^{-7}$ on Chromosome~21.

\begin{table}[t]
\caption{\pe-level model against the chip, in cycles per solve of the final wafer-start kernel (medians of ten solves). The top rows are 400,000-haplotype chromosomes used for fitting (21, 1, 7) or error analysis (6), followed by ten unfitted builds scored before freezing; the bottom rows give the mean (largest) error over the 22 chromosomes of each held-out cohort, predicted before any launch of this kernel.}
  \label{tab:model}
  \centering\footnotesize
  {\setlength{\tabcolsep}{3.5pt}
  \setlength{\aboverulesep}{0pt}
  \setlength{\belowrulesep}{0pt}
  \renewcommand{\arraystretch}{1.2}
  \rowcolors{2}{gray!20}{white}
  \begin{tabularx}{\columnwidth}{l RRR}
    \toprule
    \hiderowcolors
    Graph & Predicted & Measured & Error \\
    \midrule
    \showrowcolors
    Chr.~21                    & 44,384  & 44,130  & $+0.58\,\%$ \\
    Chr.~1                     & 126,196 & 126,818 & $-0.49\,\%$ \\
    Chr.~6                     & 105,185 & 105,200 & $-0.01\,\%$ \\
    Chr.~7                     & 101,069 & 100,818 & $+0.25\,\%$ \\
    \midrule
    Ten more builds            & --      & --      & 0.40 (1.60)\,\% \\
    \midrule
    1M, Chr.~1                 & 163,203 & 163,794 & $-0.36\,\%$ \\
    1M, 22 chromosomes         & --      & --      & 0.55 (1.16)\,\% \\
    1000G, Chr.~1              & 46,415  & 46,316  & $+0.21\,\%$ \\
    1000G, 22 chromosomes      & --      & --      & 0.56 (1.45)\,\% \\
    \bottomrule
  \end{tabularx}
  }
\end{table}

\begin{table}[t]
\caption{$P_1$ (dependency path), $P$ (event graph, this placement), and $U$ (all placements). Each measurement is the median of ten solves, or the fastest of 3 launches for the operator and steps, on earlier builds started at the aligned host launch. The bounds assume all \pes start together; subtracting the start spread $D$ (1,450 and 1,650 cycles) gives ratios of 1.73 to 1.94. The final wafer-start solves take 44,130 and 126,818 cycles, 1.76 and 1.75 times their $P$ (25,021 and 72,564). The Lanczos run covers all 96 steps of a 30-component \pca. $^\dagger$Different reduction of Chromosome~1 (768-row pieces).}
  \label{tab:bounds}
  \centering\footnotesize
  {\setlength{\tabcolsep}{2.3pt}%
  \setlength{\aboverulesep}{0pt}
  \setlength{\belowrulesep}{0pt}
  \renewcommand{\arraystretch}{1.2}
  \rowcolors{4}{gray!20}{white}
  \begin{tabularx}{\columnwidth}{L r rrr rr}
    \toprule
    \hiderowcolors
           &          & \multicolumn{3}{c}{Lower bound} & \multicolumn{2}{c}{Measured /} \\
    \cmidrule(lr){3-5}\cmidrule(l){6-7}
    Launch & Measured & $P_1$ & $P$ & $U$ & $P$ & $U$ \\
    \midrule
    \multicolumn{7}{@{}l}{\emph{Chromosome~21}} \\
    \showrowcolors
    Solve                       & 46,918     & 4,372  & 26,896     & 11,643     & 1.74 & 4.03 \\
    Operator                    & 95,645     & 8,744  & 54,718     & 23,286     & 1.75 & 4.11 \\
    Power step                  & 112,226    & 8,744  & 62,540     & 29,648     & 1.79 & 3.79 \\
    Lanczos, $j=64$             & 129,954    & 8,744  & 71,110     & 36,710     & 1.83 & 3.54 \\
    Lanczos run                 & 12,167,970 & --     & 6,288,521  & 2,235,410  & 1.93 & 5.44 \\
    \midrule
    \hiderowcolors
    \multicolumn{7}{@{}l}{\emph{Chromosome~1}} \\
    \showrowcolors
    Solve                       & 130,919    & 6,928  & 77,269     & 56,995     & 1.69 & 2.30 \\
    Operator$^\dagger$          & 277,085    & 14,208 & 152,485    & 126,402    & 1.82 & 2.19 \\
    Power step$^\dagger$        & 293,204    & 14,208 & 160,174    & 132,748    & 1.83 & 2.21 \\
    Lanczos run$^\dagger$       & 29,770,497 & --     & 15,707,368 & 12,134,566 & 1.90 & 2.45 \\
    \bottomrule
  \end{tabularx}
  }
\end{table}

\begin{table}[t]
  \caption{Lanczos with a common start (the seed 2024).
  Times include delivery of 30 components after 96 steps (256 on 1000 Genomes), in ms
  (mean $\pm$ sample SD of ten runs). Ratios use unrounded means.}
  \label{tab:pca-gpu}
  \centering\footnotesize
  {\setlength{\tabcolsep}{2pt}
  \renewcommand{\arraystretch}{1.15}
  \begin{tabularx}{\columnwidth}{@{}Lrrr@{}}
    \toprule
    Graph & CS-3 & GH200 & GH200/CS-3 \\
    \midrule
    Chr.~21, 400k & $36.72\pm1.77$ & $422.91\pm1.20$ & $11.52\times$ \\
    Chr.~1, 400k & $59.66\pm4.67$ & $1092.31\pm2.71$ & $18.31\times$ \\
    Chr.~1, 1M & $95.17\pm7.44$ & $1461.51\pm1.41$ & $15.36\times$ \\
    1000G Chr.~1 & $93.26\pm8.44$ & $1229.21\pm2.04$ & $13.18\times$ \\
    \midrule
    \multicolumn{4}{l}{Independent relative residuals evaluated in FP64}\\
    Graph & CS-3 max.$^{a}$ & GH200 max. & GH200 $\le 10^{-6}$ \\
    \midrule
    Chr.~21, 400k & $8.17\times10^{-7}$ & $4.52\times10^{-6}$ & 102/300 \\
    Chr.~1, 400k & $1.00\times10^{-6}$ & $8.99\times10^{-7}$ & 300/300 \\
    Chr.~1, 1M & $1.12\times10^{-6}$ & $3.68\times10^{-5}$ & 183/300 \\
    1000G Chr.~1 & $5.02\times10^{-7}$ & $2.14\times10^{-6}$ & 22/300 \\
    \bottomrule
  \end{tabularx}}
  \par\raggedright
  $^{a}$Only the final CS-3 run has a recorded maximum
  (30 components, rounded). GH200 maxima and counts cover
  all ten runs (300 components). The maxima have different
  sample sizes.
\end{table}

\paragraph{Eigenpair Accuracy}

On 1000 Genomes Chromosome~1, all 5,759,060 mutation outputs matched PyGRGL within a relative error of $2.7 \times 10^{-5}$ for a normally distributed random $w$. 
On chromosomes~21 and~1 at 400,000 haplotypes, the largest errors were $1.6 \times 10^{-4}$ and $3.1 \times 10^{-4}$, respectively.
Each of the 610 Lanczos runs satisfied its stopping criterion, which bounds the relative residual estimate $\beta_k \lvert e_k^\top s_i \rvert/\lvert\theta_i\rvert$ from the tridiagonal matrix (\secref{sec:bg-pca}) rather than the residual itself.
The relative residuals were evaluated directly in FP64 on the final run of each ten-run set (61 runs).
Checked in double precision, the eigenvalues agree with ARPACK for the same operator within $3.6 \times 10^{-7}$, the eigenvectors have cosine $1.000000000$ in the six jobs compared with it, and the relative residuals are at most $1.0 \times 10^{-6}$ at 400,000 haplotypes with standardized weights.
Exceptions occur mostly at one million haplotypes, where the double-precision residual can exceed $10^{-6}$. The maximum relative residual reaches $1.1 \times 10^{-6}$ in the fixed-start Chromosome~1 run, and 7 of the 22 runs weighted by counts have components above $10^{-6}$ (up to $1.4 \times 10^{-6}$); a separate three-run experiment with count weights on Chromosome~1 at 400,000 haplotypes reaches $1.7 \times 10^{-6}$.
Over more than 60 CS-3 runs at 400,000 haplotypes, the maximum relative eigenvalue error was $2.79\times10^{-7}$.
Over two runs of an earlier build at one million haplotypes, the maximum relative eigenvalue error was $1.97\times10^{-7}$, and the runs' maximum relative residuals were $6.49\times10^{-7}$ and $9.98\times10^{-7}$.
The first of these two runs is the one used in the CPU comparison in Appendix~\ref{app:baselines}.
On 1000 Genomes Chromosome~1 with driver-generated starts, the maximum relative eigenvalue error across ten runs was $1.97\times10^{-7}$.
The final run's maximum relative residual was $5.65\times10^{-7}$.

\paragraph{Same-Start Comparison}

In the same-start comparison (Table~\ref{tab:pca-gpu}), independent FP64 residuals cover all ten GH200 runs and the final CS-3 run for each graph.
On 1000 Genomes Chromosome~1, we reconstructed the GPU operator from the unreduced adjacency matrix and mutation map and verified all 5,759,060 carrier counts, the standardized weights, and the starting vector against the reference digests.
To isolate runtime from variation in convergence, we also fix the GH200 computation at 96 Lanczos steps on the three simulated graphs. 
Over ten runs per graph, the runtimes were $421.12\pm1.25$, $1091.54\pm2.52$, and $1466.27\pm4.61$~ms (mean $\pm$ sample SD), in table order.
Of 300 eigenpairs per graph, 103, 299, and 197, respectively, met the $10^{-6}$ relative residual threshold.
These trials are excluded from the stopping-rule timing averages.

\paragraph{General Factors against cuSPARSE}

The A100 results use one NVIDIA A100-SXM4-40GB GPU on Perlmutter at NERSC (CUDA 13.2). On the CS-3, we solved with IC(0) factors of five SuiteSparse matrices (apache2 and thermal2 in natural and multicolor order, parabolic\_fem in natural order with two placements, and ecology2 and G3\_circuit in multicolor order) and with the complete factor of a $300 \times 300$ 2D Laplacian, covering nine cases from 2 to 3,180 rounds, with every output verified against double precision.
Both devices used the same factors with different right-hand sides. The A100 timings include only the cuSPARSE solve phase with device-resident vectors.
Over the nine cases in \secref{sec:eval-app}, the CS-3 kernel is 1.9 to 16$\times$ faster than the A100.
When the CS-3 host link is included, the A100 is 4.4 to 7.6$\times$ faster with one solve at a time and 2.4 to 4.0$\times$ faster with eight queued solves on the six cases with the shortest kernels.
The wafer wins when the kernel is long, with eight queued (1.3$\times$ on thermal2 and apache2 in natural order, 2.8$\times$ on the Laplacian), or, on the Laplacian, also with one at a time (2.3$\times$).

\paragraph{Lanczos on an NVIDIA A100}

The three-run FP32 A100 means for 30 components were 0.65, 1.88, and \SI{2.62}{\second}, in the order of Table~\ref{tab:pca-gpu}.
The runs apply \mikado's operator with the wafer's reorthogonalization and stopping rule for 96 steps on chromosomes~21 and~1 and at one million haplotypes, using the wafer runs’ seed (seed 2024; the A100 runs did not log their digest).
Only 10, 30, and 22 of the 30 FP32 components met the $10^{-6}$ target; all remained below $10^{-5}$, with residuals verified in FP64 during the final repetition of each configuration.

One FP32 run per graph consumed 0.40, 1.13, and \SI{1.51}{\kilo\joule} of measured node energy (Cray power counters, including the CPU, memory, and three idle GPUs).
The CS-3, at its rated power of \SI{27}{\kilo\watt}, would consume 1.4 to 2.5$\times$ as much energy per \pca as the A100 node, compared with roughly 4 to 7$\times$ the GPU-only energy of the GH200 (\secref{sec:eval-app}).
The CS-3 energy is an estimate; the actual CS-3 power during execution was not measured.

\section{CPU Correctness Reference}
\label{app:baselines}

The CPU run checks correctness and is not a speed baseline. One pinned EPYC core running FP64 PyGRGL took \SI{1609.1}{\second} for one million haplotypes, compared with \SI{166.7}{\milli\second} for a CS-3 run of an earlier build from the same reconstructed starting vector.
Both used the standardized operator, ran 96 steps, and returned 30 components to worker memory, with maximal relative residuals of $5.93 \times 10^{-12}$ on the CPU and $6.49 \times 10^{-7}$ on the CS-3.
The CPU clock starts with the prepared starting vector, whereas the CS-3 clock includes preparing and uploading it, and each timing is a single observation.

\section{Tables Behind the Figures}
\label{app:tables}

Tables~\ref{tab:model}, \ref{tab:bounds}, and~\ref{tab:pca-gpu} summarize the data shown in Figures~\ref{fig:model-error}, \ref{fig:bounds}, and~\ref{fig:pca-time}.

\end{document}